# A magneto-elastoplastic constitutive framework for ferromagnetic materials: Coupled evolution of dislocations and magnetic domains

Qingfeng Wang[a], Zifeng Yuan[a], Mohan Chen[a], Yin Zhang[a,]*, Jörg Schröder[b], Huiling Duan[a,]*

[a] *School of Mechanics and Engineering Science, Peking University, Beijing 100871, China*

[b] *Institute of Mechanics, University of Duisburg-Essen, Universitätsstr. 15, 45141 Essen, Germany*

**Abstract**

Elastoplastic deformation is known to alter the magnetic properties of ferromagnetic materials, distorting hysteresis loops and degrading key magnetic parameters through internal stresses and interactions between lattice defects and magnetic domain walls. Although these mechanisms are known, their integration into a constitutive model including the evolution of mechanical and magnetic internal variables with the loading history remains an open challenge. We propose a magneto-elastoplastic constitutive framework that combines slip-system dislocation-density evolution with orientation-dependent magnetic hysteresis within crystal plasticity. The interaction between the two subsystems is described through the stress dependence of magnetoelastic energy and the pinning of domain walls by deformation-induced defects. The framework is assessed against responses under purely mechanical and purely magnetic loading, and is then applied to track the evolution of magnetic hysteresis throughout elastoplastic deformation. Analysis of magnetic texture and the $<100>$ domain family reveals that magnetic loading reconstructs the texture through selective domain expansion and contraction, while the non-monotonic magnetoelastic response reflects the dominance of different magnetoelastic-energy contributions across different stress regimes. During plastic deformation, dislocation pinning suppresses the amplitude and slope of domain evolution and increases its lag, thereby reducing magnetization variation and differential susceptibility while raising coercivity. These results identify a quantitative, domain-scale connection between microstructural evolution and macroscopic magnetic hysteresis under elastoplastic deformation.

*Corresponding authors, yinzhang@pku.edu.cn (Y. Zhang), hlduan@pku.edu.cn (H. Duan)

# 1. Introduction

The performance of soft magnetic materials in electric motors and energy-conversion systems depends on both their initial microstructure and their mechanical processing history (Gutfleisch et al., 2011; Silveyra et al., 2018). Cutting, punching, forming and joining can introduce heterogeneous plastic deformation and residual stresses, which alter magnetization, permeability and hysteresis. Measurements on manufactured stator cores and coupled analyses of cut-edge damage in electrical steels illustrate the importance of these effects for magnetic performance (Mierczak et al., 2020; Yadav et al., 2026). Predictive constitutive models should therefore connect processing-induced changes in the mechanical state to the subsequent magnetic response. For quasistatic applications, a central requirement is to distinguish the influence of the current stress state from the persistent effects of plastic deformation.

The physical basis of this coupling is well established. Magnetic domain configurations reflect the competition between exchange, magneto-crystalline anisotropy, magnetostatic and magnetoelastic energies (Hubert & Schäfer, 2011; Jiles, 1991). Lattice defects and their associated stress fields can modify these configurations and impede domain-wall motion. Seeger et al. (1964) combined micromagnetics, dislocation theory and statistical arguments to describe the influence of lattice defects on magnetization curves, including the deformation dependence of reversible susceptibility and coercivity. Recent in situ observations (Bhatti et al., 2019; Kong et al., 2023; Lichte & Lehmann, 2008) reveal that atomic magnetic moments in ferromagnetic grains spontaneously form distinct domains separated by domain walls to minimize exchange, magnetoelastic, magnetostatic, and demagnetization energies (Hubert & Schäfer, 2011; Jiles, 1991). Furthermore, material defects generated during processing or plastic deformation perturb local moment alignments, yielding complex microscale domain structures (Han et al., 2022; Han et al., 2024; Tang et al., 2021; Yu et al., 2012). The macroscopic performance of ferromagnetic materials is dictated by the interplay between these domain structures and crystallographic defects, but the underlying mechanism is not yet fully understood. Therefore, advanced models enriched with microstructural information are needed to move beyond empirical approaches and enable the bottom-up design of novel magnetic materials.

When ferromagnetic materials are subjected to stress within the elastic regime, the morphology of their hysteresis loops undergoes measurable changes, a phenomenon known as the magnetoelastic effect. Early macroscopic experimental studies have widely revealed that this stress-induced response is material-dependent (Bozorth & Williams, 1945; Buckley & McKeehan, 1925) and governed by the polarity of the material’s magnetostriction, where tensile stress promotes magnetization in positive magnetostrictive materials and impedes it in negative ones (Bozorth, 1993). At the microscale, this phenomenon is driven by the coupling between applied stress and lattice magnetostriction, which modifies the local magnetoelastic energy. This energetic shift selectively drives the volume evolution of magnetic domains, that results in a redistribution of domain volume fractions. Many experimental observations have provided evidence that the macroscopic magnetic variations under stress are dictated by the reconstruction of internal magnetic-domain structures (Perevertov, 2017; Perevertov & Schäfer, 2012, 2016; Perevertov et al., 2015).

Beyond the elastic regime, plastic deformation induces the magnetoplastic effect, which is characterized by a degradation of macroscopic magnetic properties, including elevated coercivity, reduced initial permeability, and escalating hysteresis losses. Experimental studies demonstrated that even minimal plastic strains or micro-yielding can markedly distort the hysteresis loop and alter magnetic parameters (Domenjoud & Daniel, 2023; Iordache et al., 2003; Landgraf et al., 2000). The mechanism governing these macroscopic changes is the interplay between microstructural evolution and internal stresses. Specifically, plastic deformation generates an accumulation of crystallographic defects, which act as pinning centers that obstruct domain-wall motion (Jeudy et al., 2018; Nattermann et al., 2001; Qureshi & Chaudhary, 1972). Concurrently, the evolution of these dislocation structures induces complex internal stresses that modify the local magnetoelastic energy, forcing reconstructions of the internal magnetic configurations (Hug et al., 1996, 1997; Kaappa et al., 2024). Consequently, it is evident that the initial distribution of magnetic domains and their subsequent volume evolution are of paramount importance, as they microscopically dictate the influence of elastoplastic deformation on the magnetization and hysteresis processes.

The plasticity-induced changes in magnetization and magnetic hysteresis discussed above are referred to here as the magnetoplastic effect. However, this term is also widely used to describe the reverse direction of coupling, namely magnetic-field-induced changes in dislocation motion and plastic flow, including mechanisms involving spin-dependent dislocation–obstacle interactions (Alshits et al., 2003; Molotskii, 2000). Although the present model incorporates magnetostrictive feedback through its mechanical kinematics, it does not introduce a direct magnetic-field dependence of dislocation activation barriers or mobility, and its primary focus remains the evolution of magnetic hysteresis with mechanical loading history.

Theoretical frameworks have been developed to describe these complex magneto-mechanical behaviors, among which the phenomenological Jiles-Atherton (J-A) model is widely used in engineering (Jiles & Atherton, 1983; 1986). The model first defines an ideal anhysteretic state, representing the magnetization that the material would attain if domain walls moved freely. This ideal state is obtained through an effective-field description of inter-domain coupling. Hysteresis is then introduced as a deviation from this ideal state, governed by an energy balance between the magnetization energy supplied by the applied field and the irreversible losses dissipated at domain-wall pinning sites. The model has been extensively expanded to capture magnetoelastic coupling and crystallographic anisotropy by introducing equivalent magnetic fields (Ramesh et al., 1997; Sablik & Jiles, 1988; Sablik & Jiles, 1993). Furthermore, to account for the magnetoplastic effect, recent modifications have attempted to link the domain-wall pinning energy directly to macroscopic plastic strain (Shi, 2020; Wang et al., 2011) or dislocation density (Deng et al., 2024; Li et al., 2012). However, despite their success in engineering applications, these phenomenological J-A models exhibit inherent limitations. The pinning and coupling parameters are effective constants that must be re-identified for each deformation state, with no explicit link to the evolving microstructure. Consequently, the model can reproduce a measured hysteresis loop but cannot predict how the loop changes as dislocations accumulate and domain structures reorganize during elastoplastic deformation.

To overcome the microstructural limitations of phenomenological approaches, multiscale models explicitly incorporating magnetic-domain structures have been developed. Daniel et al. (2008; 2007) first proposed an anhysteretic multiscale theory by introducing the concept of magnetic domain volume fractions and employing a self-consistent approach to compute magnetization curves. This framework was later extended to describe the magnetic properties of thin-sheet structures by incorporating a surface demagnetization energy term (Hubert & Daniel, 2008). Furthermore, by defining an equivalent stress (Hubert & Daniel, 2011) and coupling the multiscale model with finite element methods, Bernard et al. (2011) successfully simulated the magneto-mechanical responses of complex engineering structures. Lacking the inherent capability to simulate hysteresis, early multiscale models required further refinement. Daniel et al. (2015; 2014) integrated Hauser’s energy theory (Hauser, 2004) to represent hysteretic dissipation via an irreversible magnetic field, modifying the applied load into an effective field. Subsequently, Zhao et al. (2021) developed a similar hysteresis-inclusive multiscale model by conducting an energy conservation analysis and modifying the domain volume fractions using the Jiles-Atherton theory. Plasticity-dependent internal stresses and reloading effects have been addressed by Hubert and Lazreg (2017) and Domenjoud and Daniel (2023). Taurines et al. (2024) provide a thermodynamic formulation incorporating isotropic and kinematic hardening, while Roppert et al. (2025) combine a multiscale description with an energy-based vector hysteresis framework. The research question is how the evolution of magnetic parameters is influenced by mechanical effects that take into account crystallographic slip, heterogeneous stresses, and dislocation-density evolution during loading.

To address these limitations, this work develops a magneto-elastoplastic constitutive model within a crystal plasticity framework. The mechanical response is governed by thermally activated crystallographic slip and dislocation-density evolution, with magnetostriction included in the deformation kinematics. Magnetically, domain dynamics integrate a multiscale approach with Jiles-Atherton theory. Magneto-mechanical interactions are captured through two mechanisms: macroscopic stress modulates local magnetoelastic energy, and microstructural defects pin domain walls, expressed via statistical pinning barrier theory. Ultimately, this framework predicts macroscopic magneto-elastoplastic responses, tracking the evolution of dislocations alongside the magnetic domains.

The remainder of this paper is organized as follows. Section 2 introduces the physical coupling mechanisms and formulates the dislocation and magnetic-domain evolution within a crystal plasticity framework. Section 3 verifies the model under purely mechanical and magnetic loading and presents the predicted macroscopic magneto-elastoplastic responses. Section 4 analyzes the reconstruction of magnetic texture and the evolution of the $<100>$ domain family, revealing the energy-controlled magnetoelastic mechanism and the dislocation-pinning controlled magnetoplastic mechanism. Section 5 summarizes the main conclusions.

# 2. A magneto-elastoplastic constitutive framework

This section establishes a theoretical framework governing the evolution of dislocations and magnetic domains. Section 2.1 introduces the underlying physical mechanisms. Within the crystal plasticity framework, the constitutive models for evolution of dislocation-densities and magnetic-domain volume fractions are developed in Section 2.2 and 2.3, respectively.

## *2.1 Microstructural interaction mechanisms*

Experimental characterizations of ferromagnetic materials reveal complex microstructures, including magnetic domains and crystallographic defects (Bhatti et al., 2019; Kong et al., 2023; Lichte & Lehmann, 2008). The material is abstracted into a microscopic system governed by three primary microstructural entities, as illustrated in Fig. 1(a). These entities include sub-grain magnetic domains, domain walls serving as transition boundaries, and crystallographic defects, specifically dislocations and obstacles. Within this system, the magneto-elastoplastic behavior is manifested through two distinct mechanisms: the stress effect and the pinning effect.

The stress effect influences the distribution of domain volume fractions, as illustrated in Fig. 1(b). Driven by magnetostriction, an applied stress alters the local magnetoelastic energy landscape. To minimize the total free energy, the system favors the growth of domains whose spontaneous magnetostrictive strains align favorably with the applied stress tensor (Bozorth, 1993). Through this thermodynamic driving force, stress alone redistributes domain volumes and shifts domain walls, affecting the initial magnetic configuration and its evolution during magnetic loading (Perevertov, 2017; Perevertov & Schäfer, 2012; Perevertov et al., 2015).

The pinning effect dictates how material defects impact the magnetization process, as illustrated in Fig. 1(c). When an external magnetic field is applied, macroscopic magnetization is achieved through the movement of domain walls. Deformation-induced lattice defects impede this translational motion (Li et al., 2012; Shi, 2020; Shi et al., 2018). Specifically, these defects act as pinning obstacles that impede the propagating domain walls and force the rotation of nearby magnetic moments to spatially lag. Overcoming this pinning necessitates additional magnetic work and directly causes irreversible energy dissipation. This specific dissipation serves as the primary microscopic origin of macroscopic magnetic hysteresis loss under quasi-static or low-frequency conditions where eddy currents are negligible. Other possible mechanisms, such as domain nucleation and phase boundary pinning prevalent in hard magnetic materials with particle inclusions (Goll, 2007), or grain boundary effects in fine-grained and nanocrystalline alloys (Kong et al., 2023), are not considered as primary mechanisms in this work. In other words, our study focuses on coarse-grained ferromagnetic materials, isolating the stress effect and dislocation pinning as the dominant mechanisms governing domain evolution and energy dissipation.

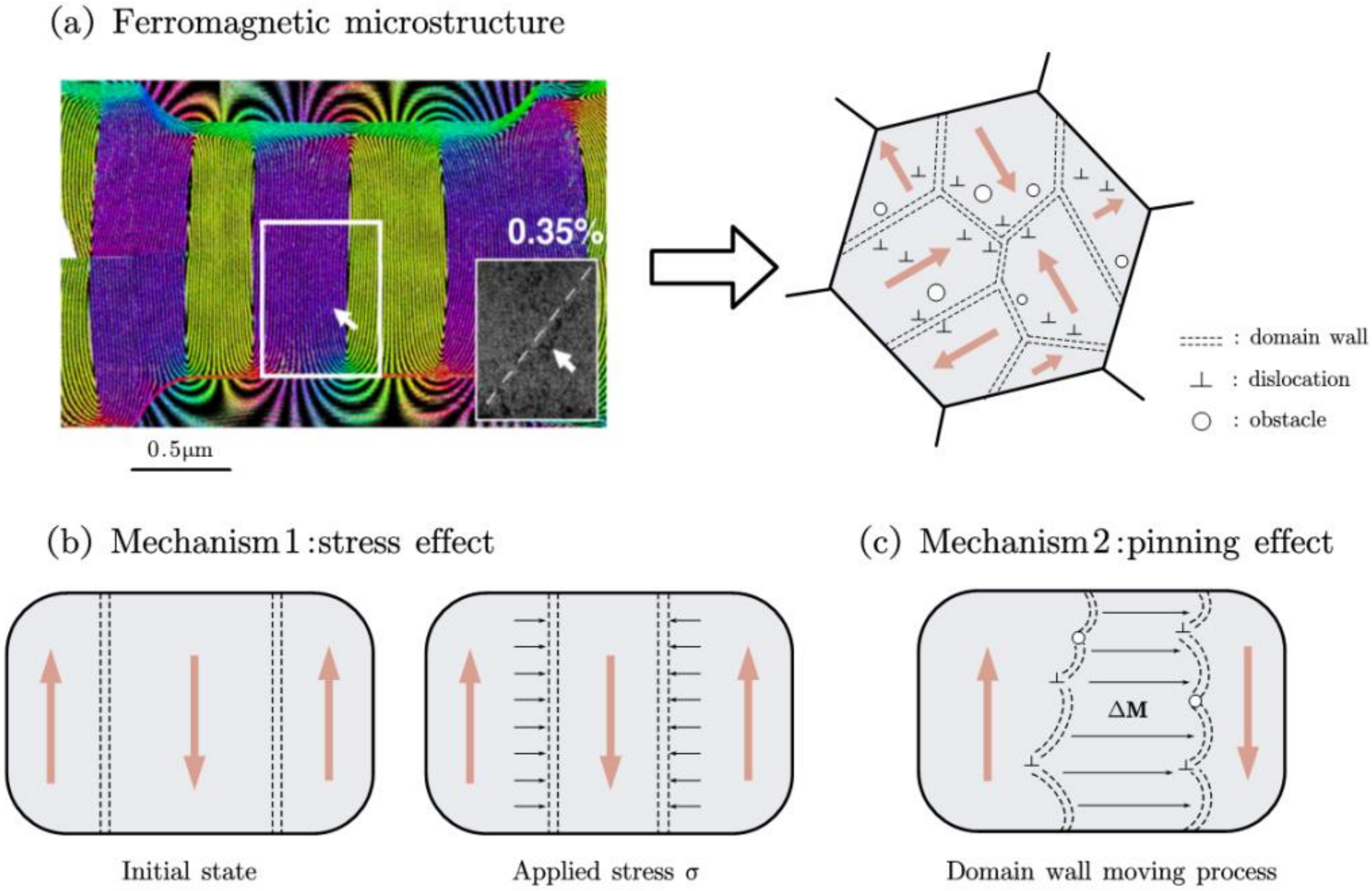

**Fig. 1.** Schematic of the microscopic magneto-elastoplastic coupling mechanisms. (a) Schematic of ferromagnetic microstructure, encompassing domain walls, and crystallographic defects. The in situ experimental observation is adapted from (Kong et al., 2023) under the Creative Commons CC BY license. (b) Mechanism 1: The stress effect governing the redistribution of domain volume fractions. (c) Mechanism 2: The pinning effect on domain-wall motion, which induces irreversible magnetic hysteresis.

### *2.2 Elastoplastic constitutive modeling based on dislocation-density evolution*

Research on dislocation-based crystal plasticity is well-established and has been implemented to simulate various physical phenomena, such as irradiation effects and electroplasticity (Wu et al., 2026; Xiao et al., 2019; Xiao et al., 2020; Yang et al., 2023; Zheng & Yi, 2025). In conventional finite-strain crystal plasticity, the total deformation gradient is multiplicatively decomposed into elastic and plastic parts, $\mathbf{F} = \mathbf{F}^{\mathrm{e}} \cdot \mathbf{F}^{\mathrm{p}}$ (Lee, 1969). The elastic part includes lattice stretching and rotation, whereas the plastic part represents crystallographic slip (Hill & Rice, 1972). For ferromagnetic crystals, this kinematic description needs to be extended to account for magnetostriction (Clayton & Lloyd, 2022; Clayton et al., 2024; Micunovic, 2006; Mićunović, 2009). In the present framework, the kinematic decomposition illustrated in Fig. 2 is adopted. $\mathcal{K}_0$ and $\mathcal{K}_{\mathrm{t}}$ denote the reference and current configurations, respectively, while $\mathcal{K}_{\mathrm{p}}$ and $\mathcal{K}_{\mu}$ denote the plastic and magnetostrictive intermediate configurations. The plastic deformation gradient $\mathbf{F}^{\mathrm{p}}$ maps $\mathcal{K}_0$ to $\mathcal{K}_{\mathrm{p}}$ and describes plastic deformation caused by dislocation slip. The magnetostrictive deformation gradient $\mathbf{F}^{\mu} = \mathbf{I} + \boldsymbol{\varepsilon}^{\mu}$ maps $\mathcal{K}_{\mathrm{p}}$ to $\mathcal{K}_{\mu}$, where $\boldsymbol{\varepsilon}^{\mu}$ is the magnetostrictive strain. Both plastic and magnetostrictive deformations are assumed to be stress-free. The elastic deformation gradient $\mathbf{F}^{\mathrm{e}}$ maps $\mathcal{K}_{\mu}$ to $\mathcal{K}_{\mathrm{t}}$, and stress is calculated from the corresponding elastic strain. Neglecting thermal deformation, damage, and phase transformations, the total deformation gradient is therefore expressed as:

$$\mathbf{F} = \mathbf{F}^{\mathrm{e}} \cdot \mathbf{F}^{\mu} \cdot \mathbf{F}^{\mathrm{p}}. \tag{1}$$

The flow rule is defined by the shear rates $\dot{\gamma}^{\alpha}$ across the Ns active slip systems, where $\mathbf{m}^{\alpha}$ and $\mathbf{n}^{\alpha}$ denote the slip direction and slip plane normal, respectively:

$$\dot{\mathbf{F}}^{\mathrm{p}} = \left( \sum_{\alpha=1}^{\mathrm{Ns}} \dot{\gamma}^{\alpha} \mathbf{m}^{\alpha} \otimes \mathbf{n}^{\alpha} \right) \cdot \mathbf{F}^{\mathrm{p}}. \tag{2}$$

To bridge deformation rates with dislocation dynamics, the Orowan mechanism (Orowan, 1934) is employed to relate the shear rate on the $\alpha$-th slip system to the mobile dislocation density $\rho^{\alpha}$ and the average dislocation velocity $v^{\alpha}$ by $\dot{\gamma}^{\alpha} = \rho^{\alpha} b v^{\alpha}$. Due to the short-range interactions between dislocations and internal obstacles, the average velocity is expressed in a thermally activated form (Cheong & Busso, 2004; Yang et al., 2023):

$$v^{\alpha} = v_0 \exp\left[-\frac{Q_{\mathrm{SR}}}{k_{\mathrm{B}}T}\left(1-\left(\frac{\left|\tau_{\mathrm{eff}}^{\alpha}\right|}{\tau_{\mathrm{SR}}}\right)^{p}\right)^{q}\right]\mathrm{sgn}\left(\tau^{\alpha}\right), \tag{3}$$

where $v_0$ is the reference dislocation velocity, $Q_{\mathrm{SR}}$ is the short-range activation energy barrier, and $\tau_{\mathrm{SR}}$ is the short-range resistance. The effective stress $\tau_{\mathrm{eff}}^{\alpha}$ driving the dislocation motion is determined by the difference between the resolved shear stress (RSS) $\tau^{\alpha}$ and the long-range resistance $\tau_{\mathrm{LR}}$:

$$\tau_{\mathrm{eff}}^{\alpha} = \begin{cases} \left|\tau^{\alpha}\right| - \tau_{\mathrm{LR}}; \text{ when } \left|\tau^{\alpha}\right| > \tau_{\mathrm{LR}}, \\ 0; \text{ when } \left|\tau^{\alpha}\right| \leq \tau_{\mathrm{LR}}. \end{cases} \tag{4}$$

The stress state driving the crystallographic slip is intrinsically linked to the elastic strain; specifically, the RSS on each slip system is calculated from the second Piola-Kirchhoff stress $\mathbf{T}^{\mathrm{PK\text{-}2}}$ using the Schmid tensor $\mathbf{R}^{\alpha} = \mathbf{m}_{\mu}^{\alpha} \otimes \mathbf{n}_{\mu}^{\alpha}$, where $\mathbf{m}_{\mu}^{\alpha}$ and $\mathbf{n}_{\mu}^{\alpha}$ denote the slip direction and slip-plane normal in the magnetostrictive intermediate configuration $\mathcal{K}_{\mu}$, respectively. Both $\mathbf{T}^{\mathrm{PK\text{-}2}}$ and $\mathbf{R}^{\alpha}$ are defined in $\mathcal{K}_{\mu}$:

$$\tau^{\alpha} = \mathbf{T}^{\mathrm{PK-2}} : \mathbf{R}^{\alpha}, \tag{5}$$

where second Piola-Kirchhoff stress is determined by the fourth-order elastic stiffness tensor $\mathbf{C}$ and the Green-Lagrange strain tensor $\mathbf{E}^{\mathrm{e}}$ through $\mathbf{T}^{\mathrm{PK\text{-}2}} = \mathbf{C}:\mathbf{E}^{\mathrm{e}}$. Subsequently, the Cauchy stress $\boldsymbol{\sigma}$ is obtained through a configuration transformation from the intermediate to the current configuration:

$$\boldsymbol{\sigma} = \frac{1}{\det \mathbf{F}} \mathbf{F}^{\mathrm{e}} \mathbf{T}^{\mathrm{PK-2}} \left(\mathbf{F}^{\mathrm{e}}\right)^{\mathrm{T}}. \tag{6}$$

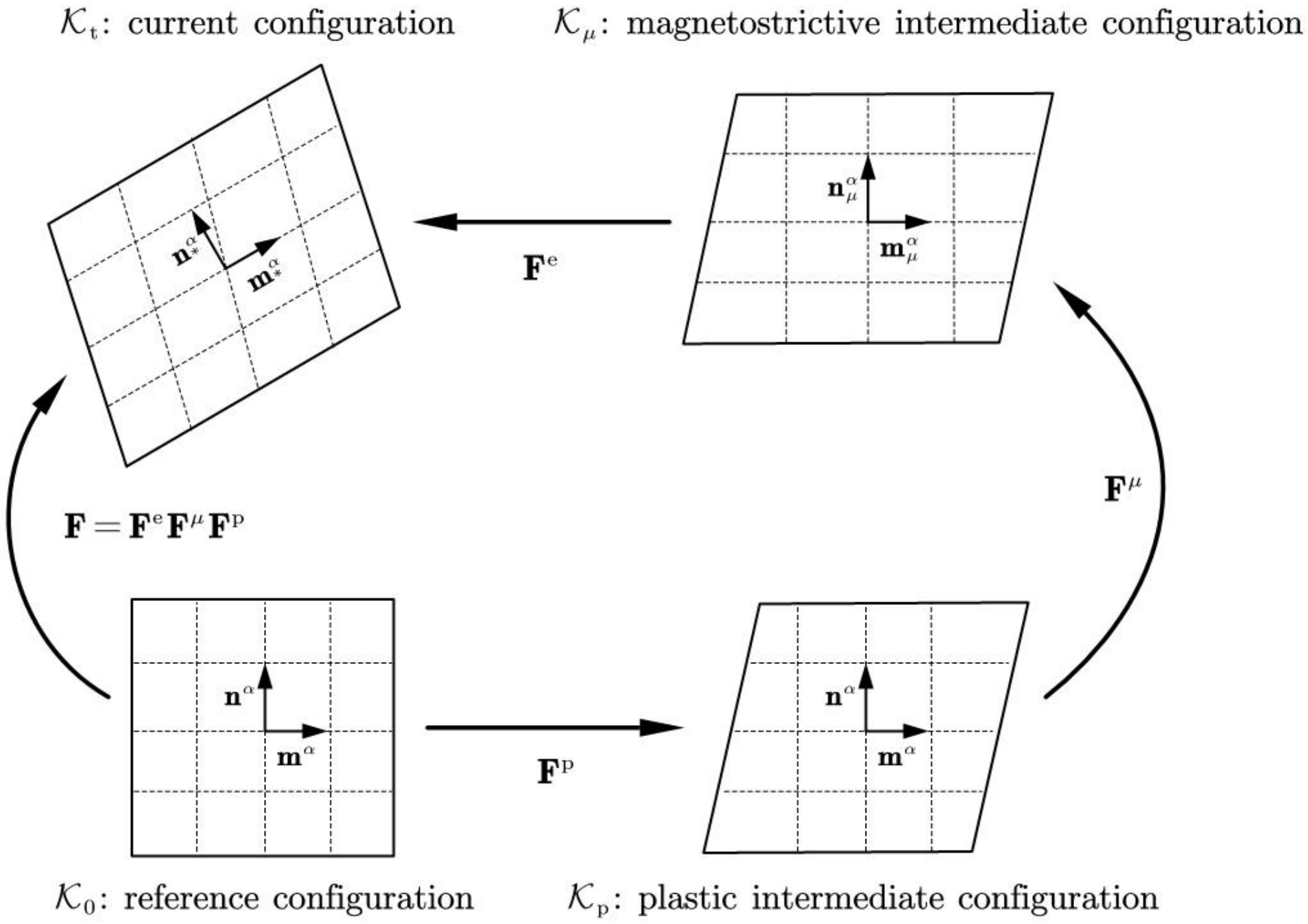

**Fig. 2.** Kinematic configurations and deformation-gradient mappings for magneto-elastoplastic deformation.

The resistance to dislocation motion, characterized by the critical resolved shear stress (CRSS), is governed by the superposition of short-range resistance $\tau_{\mathrm{SR}}$ and long-range resistance $\tau_{\mathrm{LR}}^{\alpha}$ structural impediments:

$$\tau_{\mathrm{c}}^{\alpha} = \tau_{\mathrm{SR}} + \tau_{\mathrm{LR}}^{\alpha}. \tag{7}$$

The long-range resistance encompasses both grain boundary hardening $\tau_{\mathrm{hp}}$ (Hall, 1951), formulated via the Hall-Petch relationship with the Hall-Petch coefficient $k_{\mathrm{hp}}$ and grain size $d$, and forest dislocation hardening $\tau_{\mathrm{dis}}^{\alpha}$ (Cheong & Busso, 2004):

$$\tau_{\mathrm{hp}} = k_{\mathrm{hp}} d^{-1/2} \text{ and } \tau_{\mathrm{dis}}^{\alpha} = \mu b \sqrt{\sum_{\beta=1}^{\mathrm{Ns}} \kappa^{\alpha\beta} \rho^{\beta}}, \tag{8}$$

where $\mu=\sqrt{C_{44}(C_{11}-C_{12})/2}$ is the shear modulus, and the interplay between slip systems is scaled by the dislocation interaction matrix $\kappa$, utilizing the hardening coefficient $\chi_{\mathrm{n}}$ and interaction coefficients $\omega_1$ and $\omega_2$ (Chen et al., 2018) through $\kappa^{\alpha\beta}=\chi_{\mathrm{n}}[\omega_1+(1-\omega_2)\delta^{\alpha\beta}]$. The evolution of dislocation density is captured by the Kocks-Mecking model (Chen et al., 2018; Cheong & Busso, 2004; Mecking & Kocks, 1981), tracking the multiplication and annihilation of the dislocation density $\rho^{\alpha}$:

$$\dot{\rho}^{\alpha} = \left( k_1 \sqrt{\sum_{\beta=1}^{\mathrm{Ns}} \rho^{\beta}} - k_2 \rho^{\alpha} \right) \cdot \left| \dot{\gamma}^{\alpha} \right|. \tag{9}$$

### *2.3 Magnetic hysteresis modeling based on magnetic-domain volume fraction evolution*

To describe magnetic behaviors at single-crystal level, a sub-crystal magnetic domain scale is defined wherein magnetization and magnetostrictive strain are assumed to be uniform (Daniel et al., 2008; Daniel et al., 2007). The state of a domain is characterized by its orientation $\boldsymbol{\alpha}$ and volume fraction $f$. Assuming a single crystal contains $N$ domains, and $f_{\beta}$ denotes the volume fraction of the $\beta$-th domain, the macroscopic magnetization $\mathbf{M}$ and magnetostriction $\boldsymbol{\varepsilon}^{\mu}$ can be expressed as:

$$\mathbf{M} = \left\langle \mathbf{M}_{\beta} \right\rangle = \sum_{\beta=1}^{N} f_{\beta} \mathbf{M}_{\beta} \text{ and } \boldsymbol{\varepsilon}^{\mu} = \left\langle \boldsymbol{\varepsilon}_{\beta}^{\mu} \right\rangle = \sum_{\beta=1}^{N} f_{\beta} \boldsymbol{\varepsilon}_{\beta}^{\mu}. \tag{10}$$

Under ideal, lossless magnetization conditions, where the system is assumed to be fully relaxed into a thermodynamic quasi-equilibrium state, the domain volume fractions follow the energy partition principle from statistical physics, determined by the Boltzmann distribution (Buiron et al., 1999):

$$f_{\beta}^{\mathrm{an}} = \exp\left(-A_s W_{\beta}\right) / Z, \tag{11}$$

where $Z=\sum_{i=1}^{N} \exp(-A_s W_i)$, $A_s$ is the inertia factor related to the initial magnetic susceptibility (Daniel et al., 2008), and $W_\beta$ represents the potential energy density of the $\beta$-th domain. Detailed proof can be found in **Appendix A**. This indicates that domains with lower energy states occupy larger volume fractions, driving the overall system toward energy minimization. The domain energy density comprises the magnetocrystalline anisotropy, Zeeman, and magnetoelastic contributions (Hubert & Schäfer, 2011):

$$W_\beta = W_\beta^{\text{ani}} + W_\beta^{\text{mag}} + W_\beta^{\sigma}. \tag{12}$$

The magnetocrystalline anisotropy energy density $W_\beta^{\text{ani}}$ arises from electron spin interactions and drives the magnetization vector toward the easy magnetization axes. For cubic crystals, it is expressed as:

$$W_\beta^{\text{ani}} = K_1\left(\alpha_{\beta 1}^2 \alpha_{\beta 2}^2 + \alpha_{\beta 2}^2 \alpha_{\beta 3}^2 + \alpha_{\beta 1}^2 \alpha_{\beta 3}^2\right) + K_2 \alpha_{\beta 1}^2 \alpha_{\beta 2}^2 \alpha_{\beta 3}^2, \tag{13}$$

where $K_1$ and $K_2$ are the first and second anisotropy constants, and $\alpha_{\beta i}$ are the directional components of the $\beta$-th domain orientation. The Zeeman energy density $W_\beta^{\text{mag}}$ aligns the magnetization with the external magnetic field $\mathbf{H}$:

$$W_\beta^{\text{mag}} = -\mu_0 \mathbf{H} \cdot \mathbf{M}_\beta, \tag{14}$$

where $\mu_0$ is the vacuum permeability, $\mathbf{M}_\beta = M_s \boldsymbol{\alpha}_\beta$ is the magnetization vector of the $\beta$-th domain, and $M_s$ is the saturation magnetization. The magnetoelastic energy density reflects the interplay between internal magnetism and elasticity. When only first-order stress is considered, it can be expressed as $W_\beta^{\sigma 0} = -\boldsymbol{\varepsilon}_\beta^{\mu} : \boldsymbol{\sigma}$ (Lacheisserie, 1993). However, the first-order stress term alone cannot reflect the non-monotonic variation of magnetization under increasing tensile stress, necessitating the inclusion of higher-order stress terms (Perevertov, 2017). Considering an isotropic material and isolating isotropic magnetoelastic contributions, the second-order stress term is expressed as (Hubert, 2019; Zhao et al., 2021):

$$W_{\beta}^{\sigma 0} = -\boldsymbol{\varepsilon}_{\beta}^{\mu} : \boldsymbol{\sigma} - \frac{1}{2} M_s^2 \left( \boldsymbol{\alpha}_{\beta} \otimes \boldsymbol{\alpha}_{\beta} \right) : \left( \boldsymbol{\sigma} : \mathbf{E}_{\beta} : \boldsymbol{\sigma} \right). \tag{15}$$

The explicit expression can be found in **Appendix B**. This second-order stress term introduces two morphic coefficients, $\lambda'$ and $\lambda''$, to characterize the “morphic effect” (Kraus, 1988; Mason, 1951; Mueller, 1940). Calculating the energy density through this polynomial expansion leads to unphysical unbounded growth at high stress levels. To regularize the high-stress response, the magnetoelastic energy density used for domain orientation weighting is phenomenologically bounded by a hyperbolic tangent function:

$$W_{\beta}^{\sigma} = W_{\text{lim}} \tanh\left( \frac{W_{\beta 0}^{\sigma}}{W_{\text{lim}}} \right), \tag{16}$$

where $W_{\text{lim}}$ represents the magnetoelastic energy density threshold. The total ideal magnetization and magnetostriction calculated under these theoretical conditions are given by $\mathbf{M}^{\text{an}} = \langle \mathbf{M}_{\beta} \rangle = \sum_{\beta=1}^{N} f_{\beta}^{\text{an}} \mathbf{M}_{\beta}$ and $\boldsymbol{\varepsilon}^{\mu,\text{an}} = \langle \boldsymbol{\varepsilon}_{\beta}^{\mu} \rangle = \sum_{\beta=1}^{N} f_{\beta}^{\text{an}} \boldsymbol{\varepsilon}_{\beta}^{\mu}$.

In actual materials, domain-wall expansion is impeded by defects and therefore requires a correction to the ideal domain volume fractions. Following the energy conservation analysis, the ideal magnetization energy input is decomposed into the actual magnetization energy and the magnetic hysteresis loss (Jiles & Atherton, 1983):

$$\mu_0 \int M_i^{\text{an}} \mathrm{d}H_i = \mu_0 \int M_i \mathrm{d}H_i + \mu_0 k (1 - c) \delta \int \mathrm{d}M_i^{\text{irr}}, \tag{17}$$

where $k$ is the pinning coefficient characterizing energy loss due to domain-wall pinning by defects, $\delta$ is a sign variable ($\delta=1$ when $\mathrm{d}H_i/\mathrm{d}t > 0$; $\delta = -1$ when $\mathrm{d}H_i/\mathrm{d}t < 0$), and $c$ is a dimensionless coefficient associated with reversible magnetization. According to the Jiles-Atherton theory (Jiles & Atherton, 1983; Sablik & Jiles, 1988; Sablik & Jiles, 1993), the total magnetization $\mathbf{M}$ comprises reversible $\mathbf{M}^{\mathrm{rev}}$ and irreversible $\mathbf{M}^{\mathrm{irr}}$ parts, while the ideal anhysteretic magnetization $\mathbf{M}^{\mathrm{an}}$ relates to these parts via the coefficient $c$:

$$\mathbf{M} = \mathbf{M}^{\mathrm{rev}} + \mathbf{M}^{\mathrm{irr}} \text{ and } \mathbf{M}^{\mathrm{rev}} = c\left(\mathbf{M}^{\mathrm{an}} - \mathbf{M}^{\mathrm{irr}}\right). \tag{18}$$

Substituting these identities into the energy conservation relationship, and considering $\mathrm{d}\mathbf{M}=M_s\sum_{\beta=1}^{N}\boldsymbol{\alpha}_\beta\,\mathrm{d}f_\beta$, $\mathrm{d}\mathbf{M}^{\mathrm{an}}=M_s\sum_{\beta=1}^{N}\boldsymbol{\alpha}_\beta\,\mathrm{d}f_\beta^{\mathrm{an}}$, the corrected relationship is obtained:

$$\frac{\mathrm{d}f_\beta}{\mathrm{d}H_i} = \frac{f_\beta^{\mathrm{an}} - f_\beta}{k\delta} + c\frac{\mathrm{d}f_\beta^{\mathrm{an}}}{\mathrm{d}H_i}. \tag{19}$$

The non-negativity and normalization of the domain volume fractions are preserved in the numerical implementation. Specifically, the irreversible domain fractions are updated through an exponential relaxation scheme, with non-negativity enforced and normalization applied at each increment, ensuring $f_\beta \geq 0$ and $\sum_{\beta=1}^{N} f_\beta = 1$ for $0 \leq c \leq 1$.

Bridging elastoplastic deformation with this hysteretic magnetic response requires a physical coupling between domain evolution state variables and the evolving defect density. Accordingly, the pinning coefficient $k$ and the inertia factor $A_s$ are updated as functions of the internal dislocation density $\rho$ (Kronmüller & Fähnle, 2003):

$$k = k_0\left[1 + C_k\left(\rho - \rho_0\right)^{1/2}\right] \text{ and } A_s = \frac{A_{s0}}{1 + C_{As}\left(\rho - \rho_0\right)^{1/2}}, \tag{20}$$

where $k_0$ and $A_{s0}$ are the initial coefficients, $\rho_0$ is the initial dislocation density, while $C_k$ and $C_{As}$ are the irreversible and reversible domain-wall resistance coefficients, respectively. From the perspective of domain-wall dynamics, $C_k$ represents the increasing resistance to irreversible wall displacement across pinning barriers, whereas $C_{As}$ describes the growing constraint on reversible wall bowing within local energy wells (Jeudy et al., 2018; Nattermann et al., 2001). Such reversible-to-irreversible wall transitions provide the microscopic basis for intermittent magnetization jumps, which are widely observed as Barkhausen avalanches in ferromagnetic materials and can be enhanced by defect-wall interactions such as those involving dislocations (Cizeau et al., 1997; Kaappa et al., 2024). The derivation of these dislocation-density-dependent coefficients from the statistical pinning barrier theory is provided in **Appendix C**.

# 3. Numerical results

In this section, we verify the model’s baseline responses under purely mechanical and magnetic loading, and discuss its capture of macroscopic magneto-elastoplastic effects. As the most commonly used electrical material, non-oriented (NO) Fe–3%Si steel is selected as the reference material for this study (Landgraf, 2012; Silveyra et al., 2018).

## *3.1 Finite element model and parameters calibration*

The model developed in Section 2 was implemented into ABAQUS via a VUMAT subroutine to simulate representative volume element (RVE) models shown in Fig. 3(a) and Fig. 3(b). Both RVEs are discretized into 3,375 C3D8R elements. For the polycrystal, a Voronoi tessellation generated via Neper (Quey et al., 2011) was used to construct 100 random grains with an average grain size of 72 μm (Hubert et al., 2005). The number of discrete magnetic orientation states is set to 2706. The rationality of RVE model is discussed in **Appendix D**.

Periodic boundary conditions (PBCs) were enforced (Zhang & Ding, 2020; Zhao et al., 2023), as shown in Fig. 3(c).

For NO Fe–3%Si steel, the elastic constants $C_{11}$, $C_{12}$ and $C_{44}$ are 202, 122 and 229 GPa (Hubert et al., 2005), respectively. The magnitude of the Burgers vector is 0.249 nm, and the initial dislocation density is set to $2.61\times10^{11}\,\mathrm{m}^{-2}$ for each of the $\{110\}<111>$ slip system. Since screw dislocation motion governs the thermally activated plasticity of BCC metals, the activation energy $Q_{\mathrm{SR}}$ with the obstacle profile exponents $p$ and $q$ are taken from the literature (Alankar et al., 2014). $v_0$ is estimated from the reference shear rate in BCC iron(Koester et al., 2012). While the Peierls stress for pure BCC iron is 370 MPa (Alankar et al., 2014), $\tau_{\mathrm{SR}}$ is fitted to 397.25 MPa for Fe–3%Si. Dislocation hardening coefficient $\chi_{\mathrm{n}}$ is set to 0.09 (Chen et al., 2018), based on the hardening ratios of $K_s=1.0$ and $K_l=1.4$ (Alankar et al., 2014), the interaction coefficient $\omega_1$ and $\omega_2$ are derived as 1.55 and 1.44. For dislocation evolution, the multiplication coefficient is calibrated to $2.3\times10^{8}\,\mathrm{m}^{-1}$ for the single crystal, and increased to $3.65\times10^{8}\,\mathrm{m}^{-1}$ For the polycrystal due to the restriction of grain boundaries. The annihilation coefficient is fitted to 30. The Hall-Petch coefficient is determined as $0.17\,\mathrm{MPa}\cdot\mathrm{m}^{1/2}$. These mechanical parameters are summarized in Table 1.

The magnetic parameters for NO Fe–3%Si steel are summarized in Table 2. The morphic coefficients $\lambda'$ and $\lambda''$ are taken from the literature (Hubert, 2019) as $-0.295\times10^{-6}\,\mathrm{MPa}^{-1}$ and $1.18\times10^{-6}\,\mathrm{MPa}^{-1}$. The initial pinning coefficient, reversibility coefficient, and initial inertia factor are assigned values of 200 A/m, 0.1 (Zhao et al., 2021), and 0.009 $\mathrm{m}^3/\mathrm{J}$ (Hubert, 2019), respectively. The domain-wall resistance coefficients $C_k$ and $C_{As}$, together with $W_{\mathrm{lim}}$, are calibrated against experiments. The calibration process is listed in **Appendix E**.

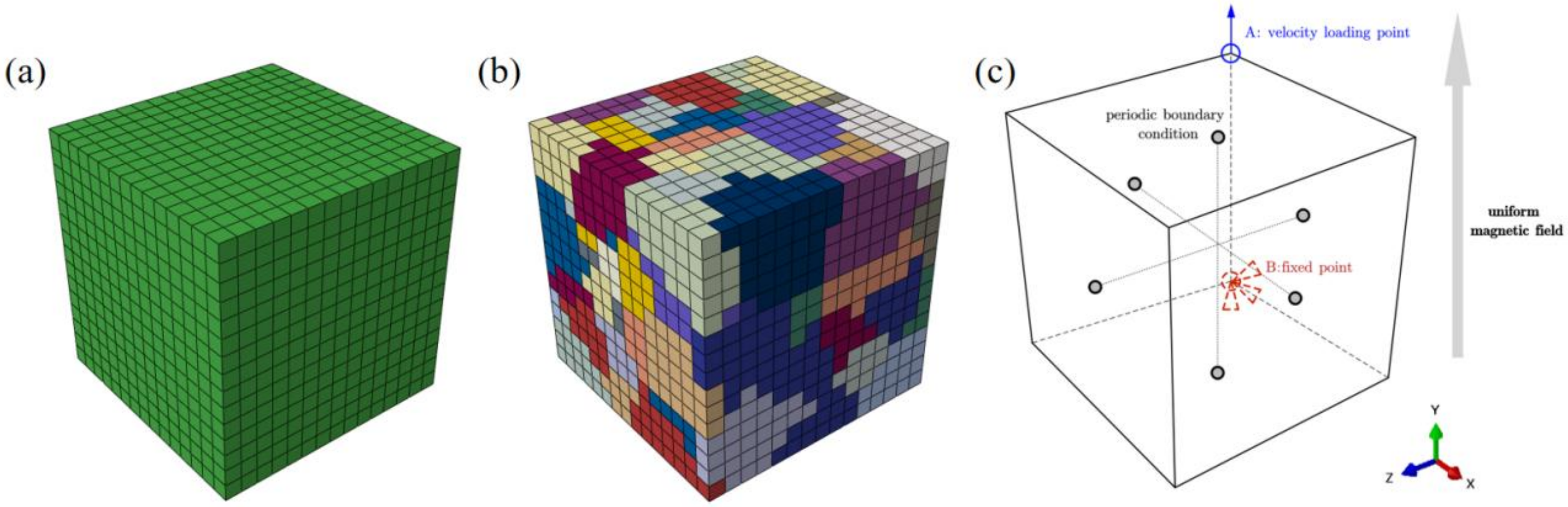

**Fig. 3.** Computational configurations of the RVE models: (a) single crystal, (b) polycrystal with 100 random grains, and (c) schematic of the PBCs and applied loading.

**Table 1.** Mechanical parameters for NO Fe–3%Si

| Parameters | Description | Value | Ref. |
| --- | --- | --- | --- |
| $b$ | Magnitude of the Burgers vector | 0.249 nm | a |
| $Q_{\mathrm{SR}}$ | Activation energy | $2.8×10^{-19}$ J | a |
| $p/q$ | Obstacle profile exponent | 0.71/1.71 | a |
| $v_0$ | Reference dislocation velocity | $1×10^{6}$ m/s | b |
| $\tau_{\mathrm{SR}}$ | Short-range resistance | 397.25 MPa | - |
| $\chi_{\mathrm{n}}$ | Dislocation hardening coefficient | 0.09 | c |
| $\omega_1/\omega_2$ | Interaction coefficient | 1.55/1.44 | a |
| $k_1$(SC/PC) | Multiplication coefficient<br>(SC: Single Crystal, PC: Polycrystal) | $2.3×10^{8}\ \mathrm{m}^{-1}/3.65×10^{8}\ \mathrm{m}^{-1}$ | - |
| $k_2$ | Annihilation coefficient | 30 | - |
| $k_{\mathrm{hp}}$ | Hall-Petch coefficient | 0.17 $\mathrm{MPa·m}^{1/2}$ | - |

a: Ref.(Alankar et al., 2014); b: Ref.(Koester et al., 2012); c: Ref.(Chen et al., 2018)

**Table 2.** Magnetic parameters for NO Fe–3%Si

| Parameters | Description | Value | Ref. |
| --- | --- | --- | --- |
| $M_s$ | Saturation magnetization | 1.61 MA/m | a |
| $K_1$ / $K_2$ | Magnetocrystalline anisotropy constants | 38 $kJ/m^3$ / 0 $kJ/m^3$ | a |
| $\lambda_{100}$ / $\lambda_{111}$ | Magnetostriction constants | $23.5×10^{-6}$ / $-4.5×10^{-6}$ | a |
| $\lambda'$ / $\lambda''$ | Morphic coefficient | $-0.295×10^{-6}$ $MPa^{-1}$ / $1.18×10^{-6}$ $MPa^{-1}$ | a |
| $k_0$ | Initial pinning coefficient | 200 A/m | b |
| $c$ | Reversibility coefficient | 0.1 | b |
| $A_{s0}$ | Initial inertia factor | 0.009 $m^3/J$ | - |
| $C_k$ / $C_{As}$ | Irreversible/reversible domain-wall resistance coefficient | $7.05×10^{-8}$ m / $5.65×10^{-7}$ m | - |
| $W_{\text{lim}}$ | Magnetoelastic energy density threshold | 0.2 $kJ/m^3$ | - |

a: Ref.(Hubert, 2019); b: Ref.(Zhao et al., 2021)

### *3.2 Mechanical and magnetic behaviors*

The model’s capability to describe behaviors under pure mechanical and magnetic loading conditions is demonstrated here. First, simulations are performed on both single-crystal and polycrystalline configurations to evaluate the mechanical response. As illustrated in Fig. 4(a), the engineering stress-strain curves for single crystals loaded along the [1 1 0] and [4 11 0] directions at a strain rate of $5×10^{-4}$ $s^{-1}$ reproduce the anisotropic yielding and orientation-dependent strain hardening measured by Hull (1963). For the polycrystal, the macroscopic uniaxial tension response at a strain rate of $1×10^{-4}$ $s^{-1}$ is evaluated against the experimental data reported by Hubert et al. (2005), as shown in Fig. 4(b). The predicted stress-strain curve and the corresponding strain hardening rate trace the experimental trends throughout the plastic deformation stage. Specifically, the rapid initial decrease and subsequent stabilization of the hardening rate reflect the interplay of latent hardening mechanisms and progressive dislocation accumulation. These baseline results verify the elastoplastic formulation prior to introducing magnetic fields.

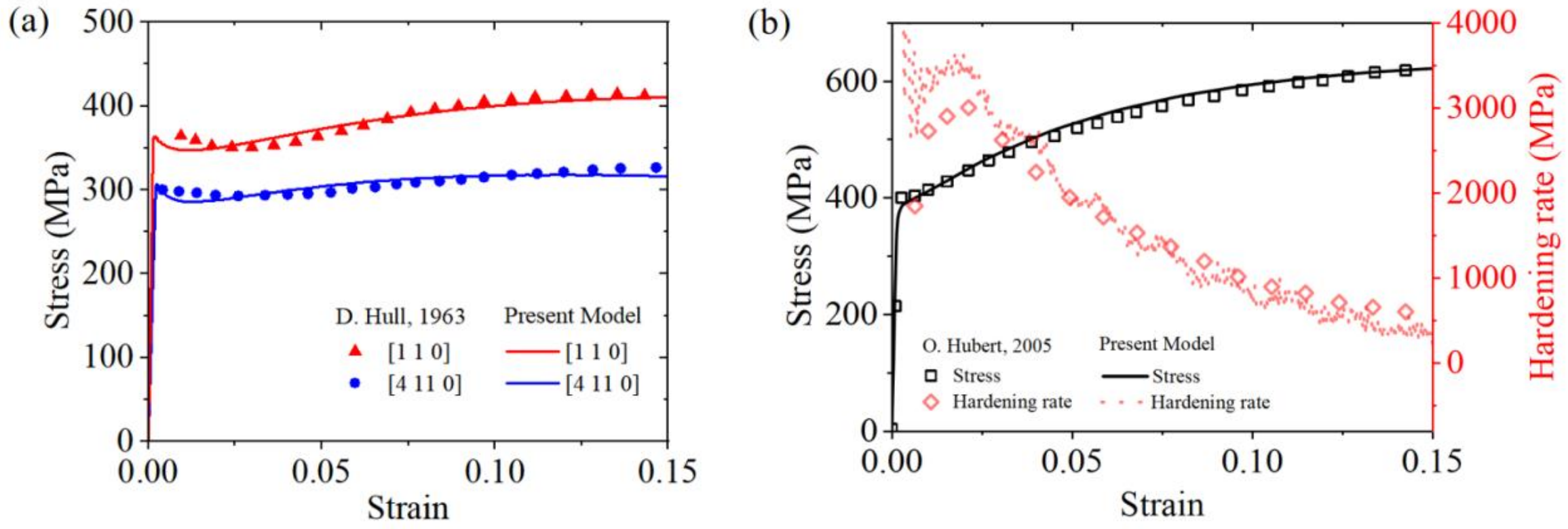

**Fig. 4.** Validation of the model under mechanical loading. (a) Comparison of the simulation results of single-crystal NO Fe–3%Si with the experimental data (Hull, 1963) at a strain rate of $5 \times 10^{-4}$ $s^{-1}$ . (b) Comparison of simulation results of polycrystalline NO Fe–3%Si with the experimental data (Hubert et al., 2005) at a strain rate of $1 \times 10^{-4}$ $s^{-1}$.

To assess the purely magnetic responses, single-crystal magnetization processes are simulated. As shown in Fig. 5(a), the computed magnetization curves for the <100>, <110>, and <111> orientations reproduce the clear magnetic anisotropy measured by Williams (1937). Furthermore, the orientation-dependent magnetostriction presented in Fig. 5(b) agrees well with theoretical calculations based on Heisenberg (1931), showing continuous elongation along the <100> direction and distinct contraction along the <111> axis.

For the polycrystalline model, the simulated macroscopic magnetization curve and the longitudinal ($\varepsilon_{//}$) and transverse ($\varepsilon_{\perp}$) magnetostrictive strains depicted in Fig. 6(a) and Fig. 6(b) match the self-consistent computational benchmarks reported by Hubert (2019). The model shows the underlying magnetization processes, as illustrated by the local magnetic states in Fig. 6(c1–c3). The local magnetic moments do not remain pinned to the <100> easy axes; instead, their spatial orientations dynamically evolve. Specifically, this progression initiates with a rather disordered magnetic moment distribution, as observed in Fig. 6(c1). As the field increases in Fig. 6(c2), the evolution is further driven by magnetic moment rotation to overcome anisotropy energy barriers. Finally, upon approaching macroscopic saturation in Fig. 6(c3), the moments across the aggregate nearly reorient toward the external field direction.

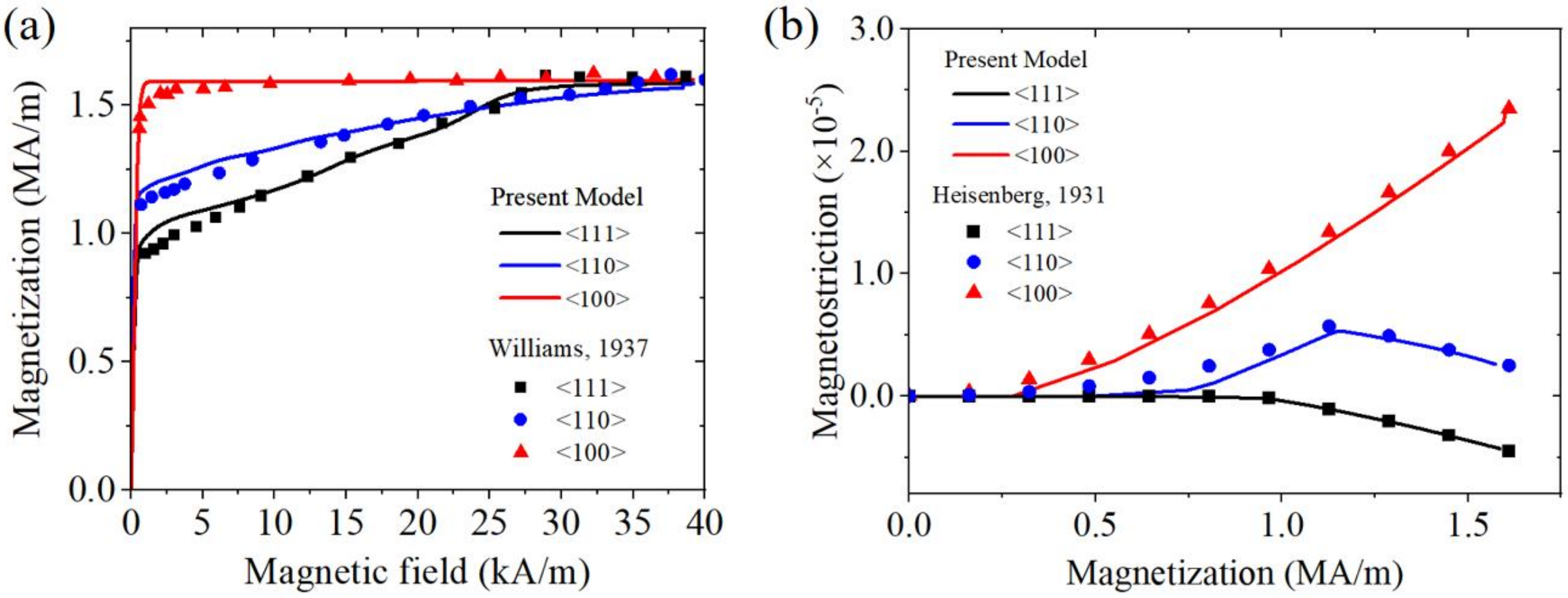

**Fig. 5.** Validation of the model under magnetic loading. (a) Comparison of the simulation results with the experimental data of single-crystal Fe–Si (Williams, 1937) (b) Comparison of the predicted single-crystal magnetostriction against the theoretical benchmark (Heisenberg, 1931).

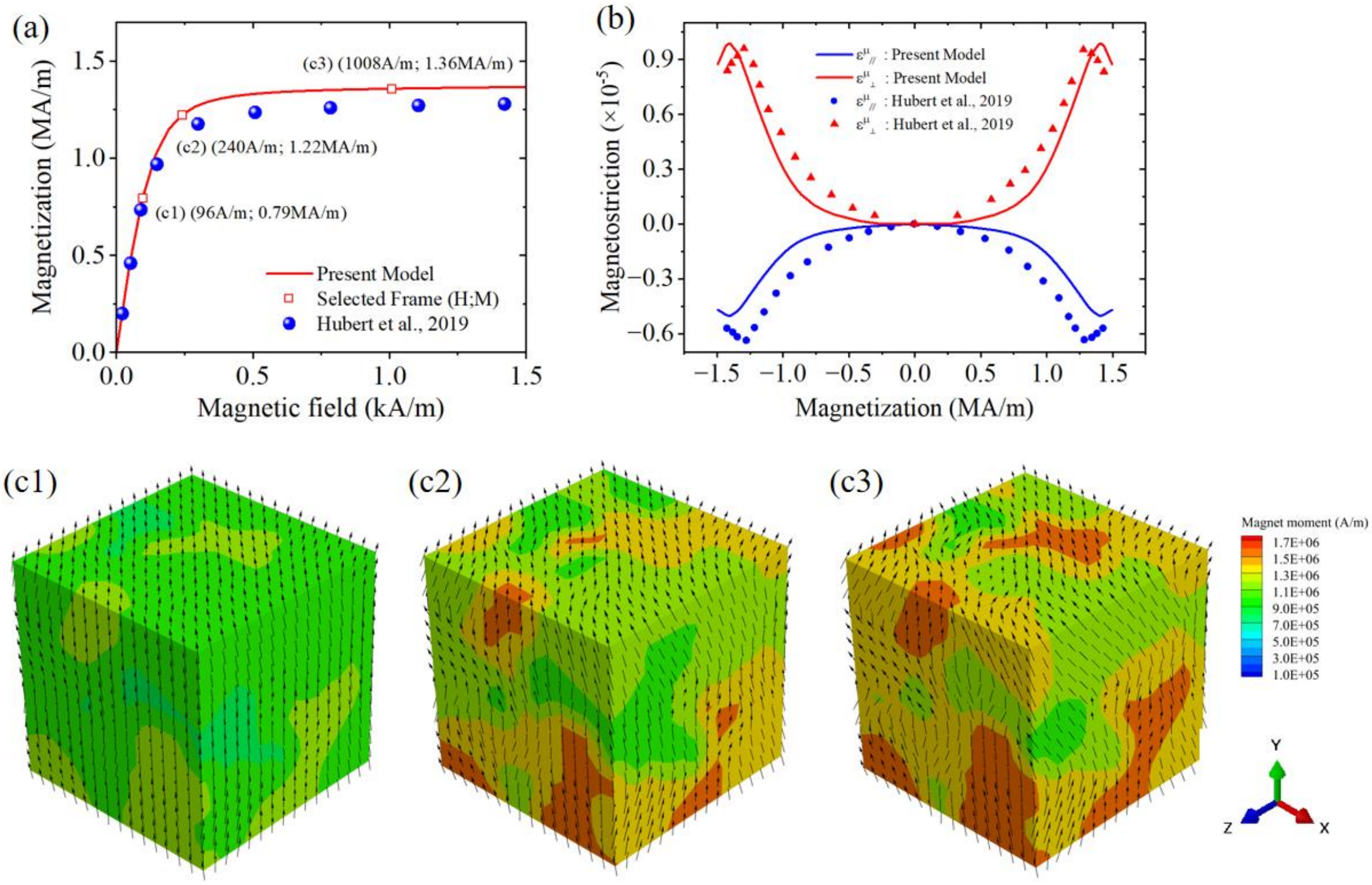

**Fig. 6.** Magnetic responses and magnetic moment evolution. (a) Comparison of the simulated magnetization curve and (b) the longitudinal/transverse magnetostrictive strains with the reference data (Hubert, 2019). (c1–c3) Evolution of the magnetic moment within the RVE. The color contour denotes the magnetization component $M_y$ along the external field direction, and the small black arrows indicate the spatial orientation of local magnetic moment vectors.

### *3.3 Magneto-elastoplastic behaviors*

Numerical simulations of the multi-field responses are conducted on the polycrystal model to investigate the magneto-elastoplastic behaviors of NO Fe–3%Si . To investigate the magnetoelastic effect, a uniform uniaxial stress is applied, together with an alternating magnetic field (amplitude 3000 A/m, frequency 1 Hz) along the loading direction. Fig. 7(a) and Fig. 7(b) present the simulated hysteresis loops under varying tensile and compressive stress levels, respectively. The magnetization exhibits pronounced tension-compression asymmetry and a non-monotonic stress dependence. These phenomena are consistent with the experimental observations by previous studies (Hubert, 2019; Perevertov, 2017; Perevertov et al., 2015). Specifically, a low tensile load (e.g., 10 MPa) promotes the magnetization process. Conversely, under a high tensile stress (e.g., 120 MPa), the load acts as an impediment to magnetization. Furthermore, compressive stress continuously suppresses the magnetization process across the evaluated range. As depicted, the non-monotonic evolution and asymmetric features match the reference computational data from Zhao et al. (2021).

The remanence and coercive field are extracted to further evaluate these macroscopic responses, as they are key characteristic parameters essential for assessing magnetic performance in engineering applications. The evolution of these parameters as functions of macroscopic strain is presented in Fig. 7(c). Within the elastic regime, these hysteresis parameters exhibit a two-stage process. The initial stage, prior to a critical strain, is governed by the second-order stress effect, resulting in a non-monotonic variation in both the relative remanence and coercive field.

This trend aligns with the experimental observations by Perevertov (2017). As the elastic strain exceeds the critical threshold, the parameters transition into a saturation zone and stabilize. This plateau reflects the phenomenological assumption of a finite upper bound for magnetoelastic energy; once the stress-induced anisotropy reaches this threshold, further elastic deformation leads to negligible variations in magnetic properties.

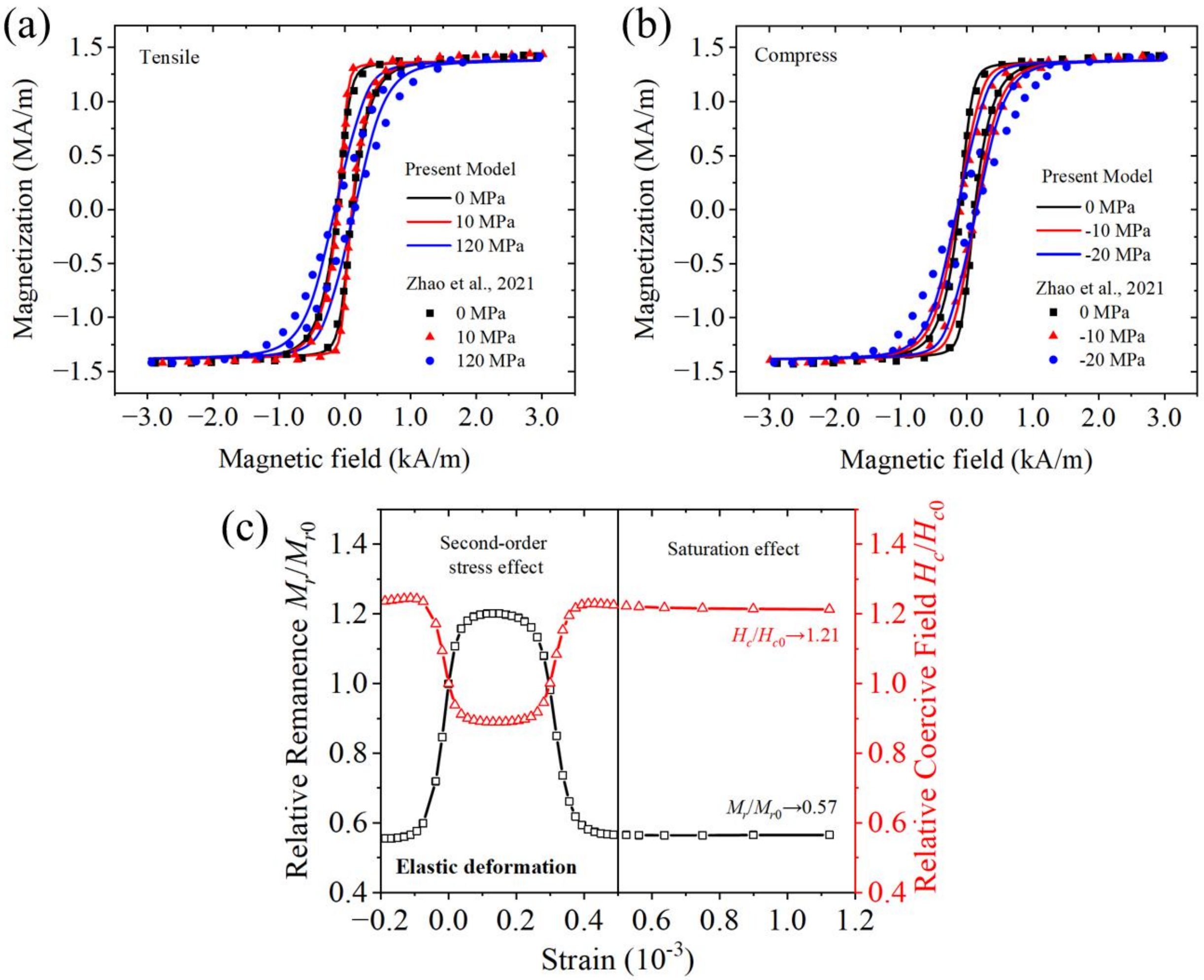

**Fig. 7.** Magnetoelastic responses of NO Fe–3%Si. (a) Tensile and (b) compressive stress effects on the magnetic hysteresis loops, compared with reference data (Zhao et al., 2021). (c) Non-monotonic evolution and saturation effects of relative remanence and relative coercive field during elastic deformation.

The magnetoplastic response is subsequently investigated through uniaxial tension simulations at a constant strain rate of $1\times10^{-4}\ \mathrm{s}^{-1}$. An alternating magnetic field with an amplitude of 3000 A/m and a frequency of 0.1 Hz is continuously applied along the loading direction. The magnetic-field period is sufficiently short relative to the characteristic time of plastic strain accumulation; hence, the mechanical state can be regarded as approximately constant within each magnetic cycle. Fig. 8(a) shows the hysteresis loops extracted at different plastic strain levels. With increasing plastic deformation, the loops become progressively wider in the field direction and compressed in the magnetization direction, indicating an increase in the coercive field accompanied by a reduction in remanence and magnetic susceptibility. This evolution is consistent with previous experimental observations (Hergli et al., 2018; Iordache et al., 2003).

Unlike the non-monotonic response in the elastic regime, the magnetic properties exhibit a persistent degradation after yielding. As shown in Fig. 8(b), the relative coercive field $H_c/H_{c0}$ increases monotonically with plastic strain, whereas the relative remanence $M_r/M_{r0}$ continuously decreases. The most pronounced variations occur during the early stage of plastic flow, followed by progressively slower changes at larger strains. This tendency reflects the rapid initial multiplication and subsequent slower accumulation of dislocations. The predicted evolution agrees well with the experimental data of Hug et al. (1997), demonstrating that the present dislocation-dependent formulation captures the principal magnetoplastic characteristics of NO Fe–3%Si.

To clarify the roles of the reversible and irreversible domain-wall resistance coefficients, $C_{As}$ and $C_k$, Fig. 9 presents a parameter sensitivity analysis. Fig. 9(a) examines the reversible coefficient while fixing the irreversible coefficient at $C_k\rho_0^{1/2}=0.125$. Increasing $C_{As}\rho_0^{1/2}$ from 0.5 to 1.5 enhances the strain-induced reduction in relative remanence. At a strain of 0.15, the relative remanence changes from approximately 0.57 to 0.29, whereas the corresponding coercive field curves in the inset remain nearly coincident. According to Eq. (20), $C_{As}$ governs the reduction in the inertia factor $A_s$ caused by dislocation accumulation. A larger $C_{As}$ therefore imposes a stronger constraint on reversible domain-wall displacement and suppresses the domain redistribution retained after removal of the magnetic field, leading primarily to a decrease in remanence.

Conversely, Fig. 9(b) examines the irreversible coefficient, while fixing the reversible coefficient at $C_{As}\rho_0^{1/2}=1.0$. Increasing $C_k\rho_0^{1/2}$ from 0.075 to 0.175 raises the relative coercive field at a strain of 0.15 from approximately 2.2 to 3.5, while the remanence curves shown in the inset remain almost unchanged. According to Eq. (20), the irreversible coefficient increases the pinning coefficient $k$ with dislocation accumulation. It characterizes the resistance associated with pinning-depinning events during irreversible domain-wall motion, requiring a higher reverse magnetic field to overcome the pinning barriers. The nearly decoupled sensitivities support the parameter separation within the investigated loading paths introduced in Eq. (20) and allow the two coefficients to be calibrated independently from the strain-dependent remanence and coercive-field data.

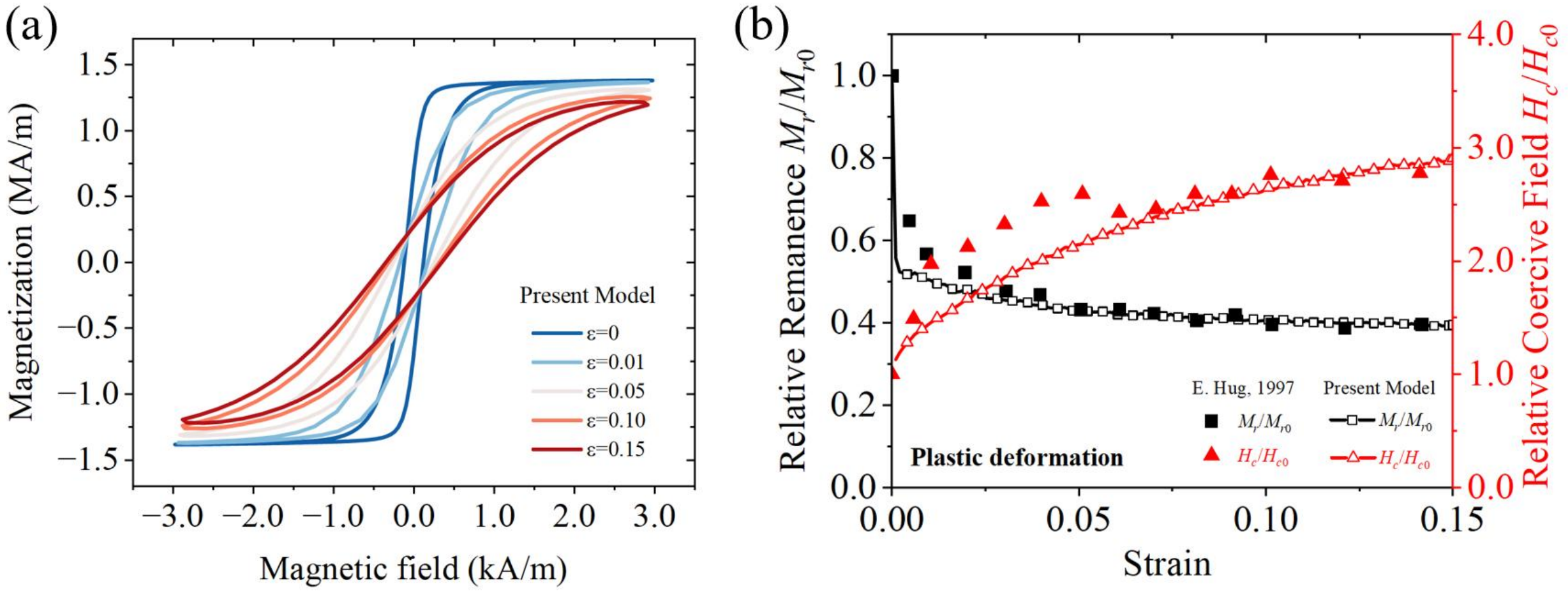

**Fig. 8.** Magnetoplastic responses of NO Fe–3%Si. (a) Magnetic hysteresis loops at various plastic strain levels. (b) Evolution of relative remanence and relative coercive field during plastic deformation, compared with experimental data (Hug et al., 1997).

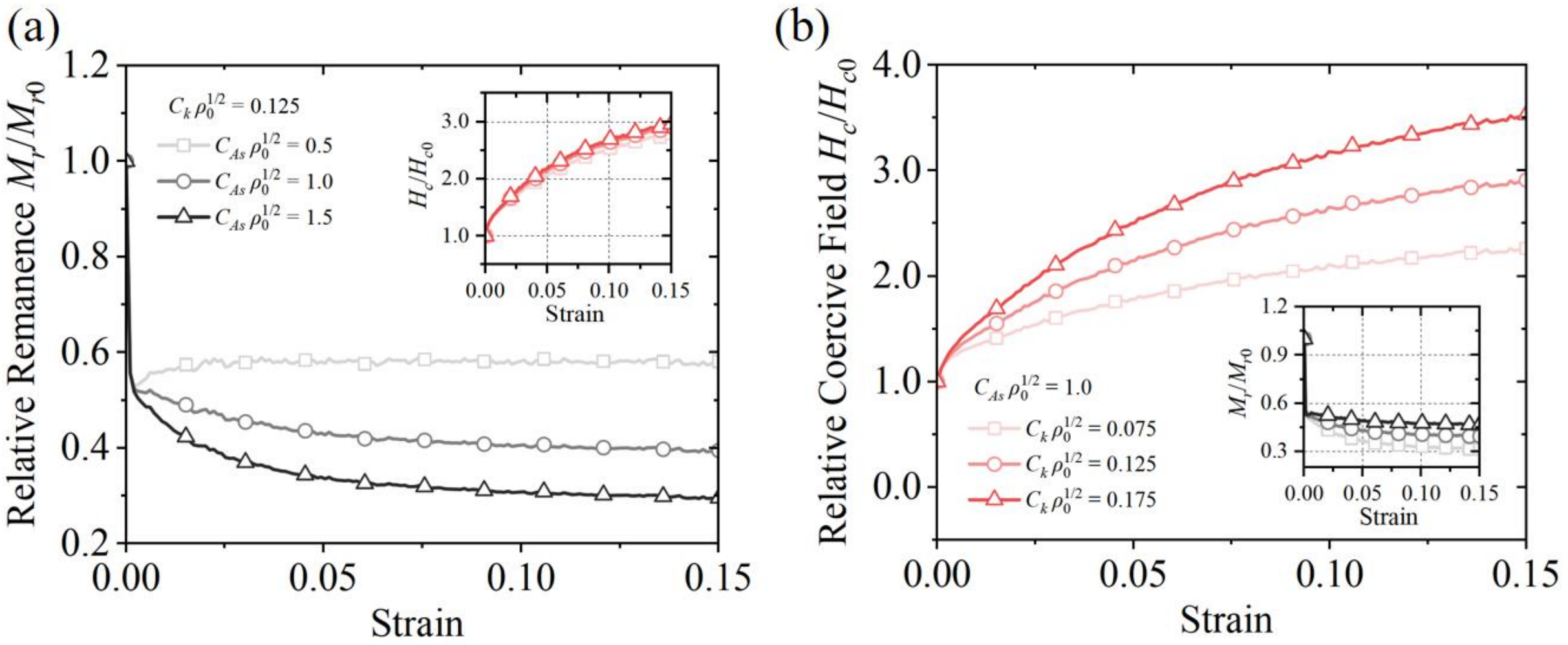

**Fig. 9.** Effects of model parameters on the magnetoplastic responses of NO Fe–3%Si. (a) Evolution of relative remanence for various $C_{As}\rho_0^{1/2}$, with the corresponding relative coercive field shown in the inset. (b) Evolution of relative coercive field for various $C_k\rho_0^{1/2}$, with the corresponding relative remanence shown in the inset.

# 4. Discussion

This section investigates the microscopic origins of the magneto-elastoplastic responses presented in Section 3.3 by analyzing the evolution of magnetic domains. Section 4.1 characterizes the reconstruction of magnetic texture under magnetic loading and plastic deformation. Sections 4.2 and 4.3 further examine how stress and dislocation accumulation modify domain evolution, thereby giving rise to the macroscopic magnetoelastic and magnetoplastic effects.

## *4.1 Evolution of magnetic texture*

Here, magnetic texture refers to the orientation distribution of magnetic domains within a selected grain. Analogous to crystallographic texture, which characterizes the preferred lattice orientations of grains, magnetic texture describes the preferred orientations of magnetization using the corresponding domain volume fractions as statistical weights. The distributions are visualized using MTEX. The color scale represents the orientation density in magnetic-orientation space: a higher density indicates that a larger domain volume is concentrated around the corresponding orientation. Therefore, these plots describe the orientation statistics of magnetic domains rather than their spatial morphology.

Fig. 10 presents the evolution of magnetic texture in a representative grain during magnetic-field reversal. Throughout the magnetization process, the magnetic-domain orientations remain primarily concentrated around the $<100>$ easy magnetization axes, consistent with experimental observations (Perevertov & Schäfer, 2016; Perevertov et al., 2015; Williams et al., 1949). At the negative maximum field, the domains occupy the $<100>$ orientations closest to the negative field direction. During field reversal, the orientation density transfers among different $<100>$ domain variants, with several variants coexisting in the intermediate-field regime. As the positive field increases, the field-favored $<100>$ domain variants selectively expand, whereas the oppositely oriented domains contract, consistent with field-driven domain-wall motion and the growth of energetically favorable domains (Han et al., 2022; Hubert & Schäfer, 2011). At the positive maximum field, the magnetic texture is dominated by the field-favored orientations. Thus, magnetization reversal is governed mainly by the redistribution of domain volume fractions among crystallographically preferred $<100>$ domain variants, rather than by a simple rotation of the magnetic texture.

Fig. 11 further compares the magnetic-texture evolution at strain levels of 1%, 5%, and 15%. At 1% strain, the orientation density responds to the applied magnetic field, and the dominant domain population is transferred over a relatively narrow field interval. The magnetic texture is therefore reconstructed rapidly from the negative-field configuration to the positive-field configuration. As the strain increases to 5%, this reconstruction extends over a wider magnetic-field range, indicating a slower redistribution of the domain volume fractions. At 15% strain, a pronounced population of domains remains away from the field-favored orientation even under a relatively high positive field, demonstrating a further retardation of magnetic-texture reconstruction.

Consequently, increasing plastic deformation both broadens the magnetic-field interval required for texture reconstruction and reduces its evolution rate. This suppressed response results from the increasing resistance to domain-wall motion associated with deformation-induced defects. A larger magnetic field is therefore required to achieve the same degree of domain redistribution. The slowed magnetic-texture reconstruction provides a model-based interpretation of the reduced differential susceptibility, increased coercive field, and progressive degradation of the hysteresis loops observed in Fig. 8.

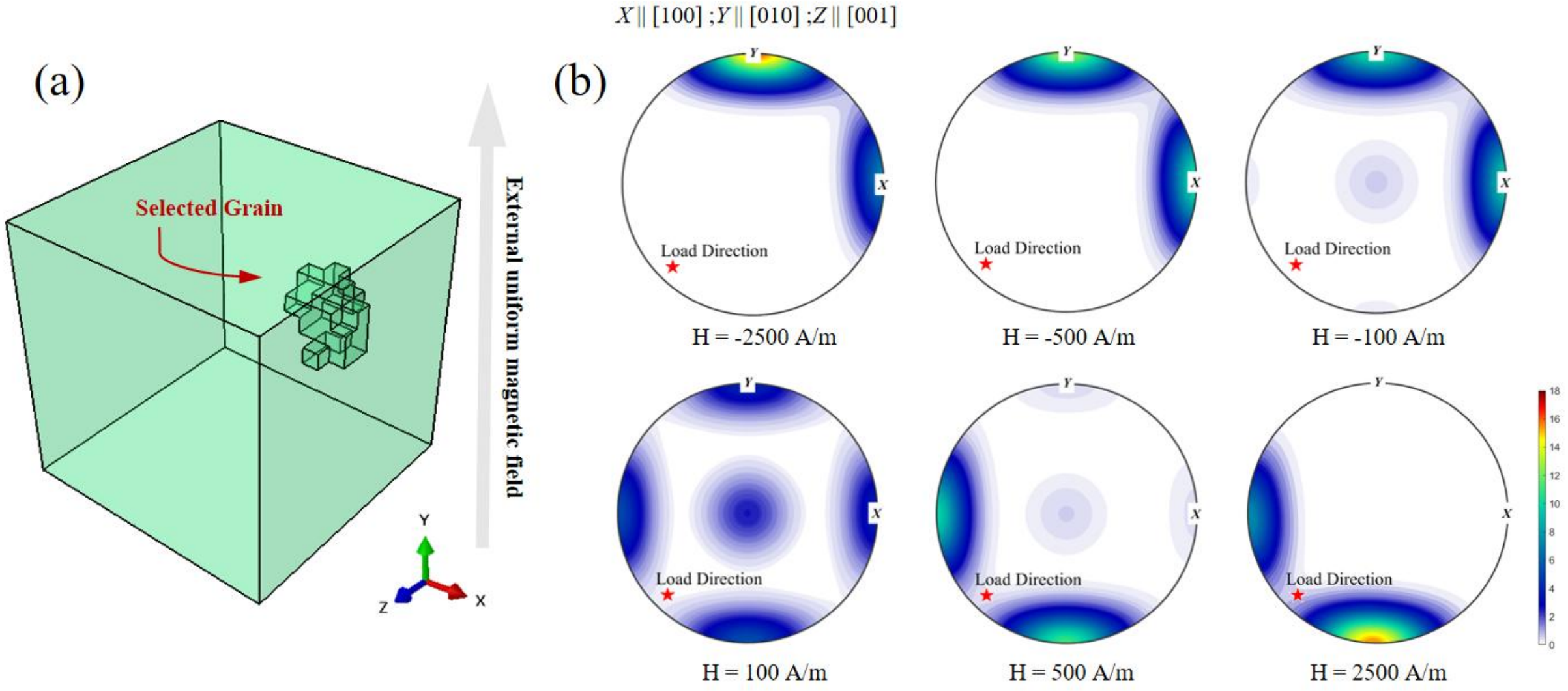

**Fig. 10.** Magnetic-texture evolution in the selected grain. (a) Selected grain and loading direction. (b) Volume-fraction-weighted magnetic-domain orientation distributions under different applied magnetic fields, shown using an antipodal representation. The red star indicates the magnetic loading direction.

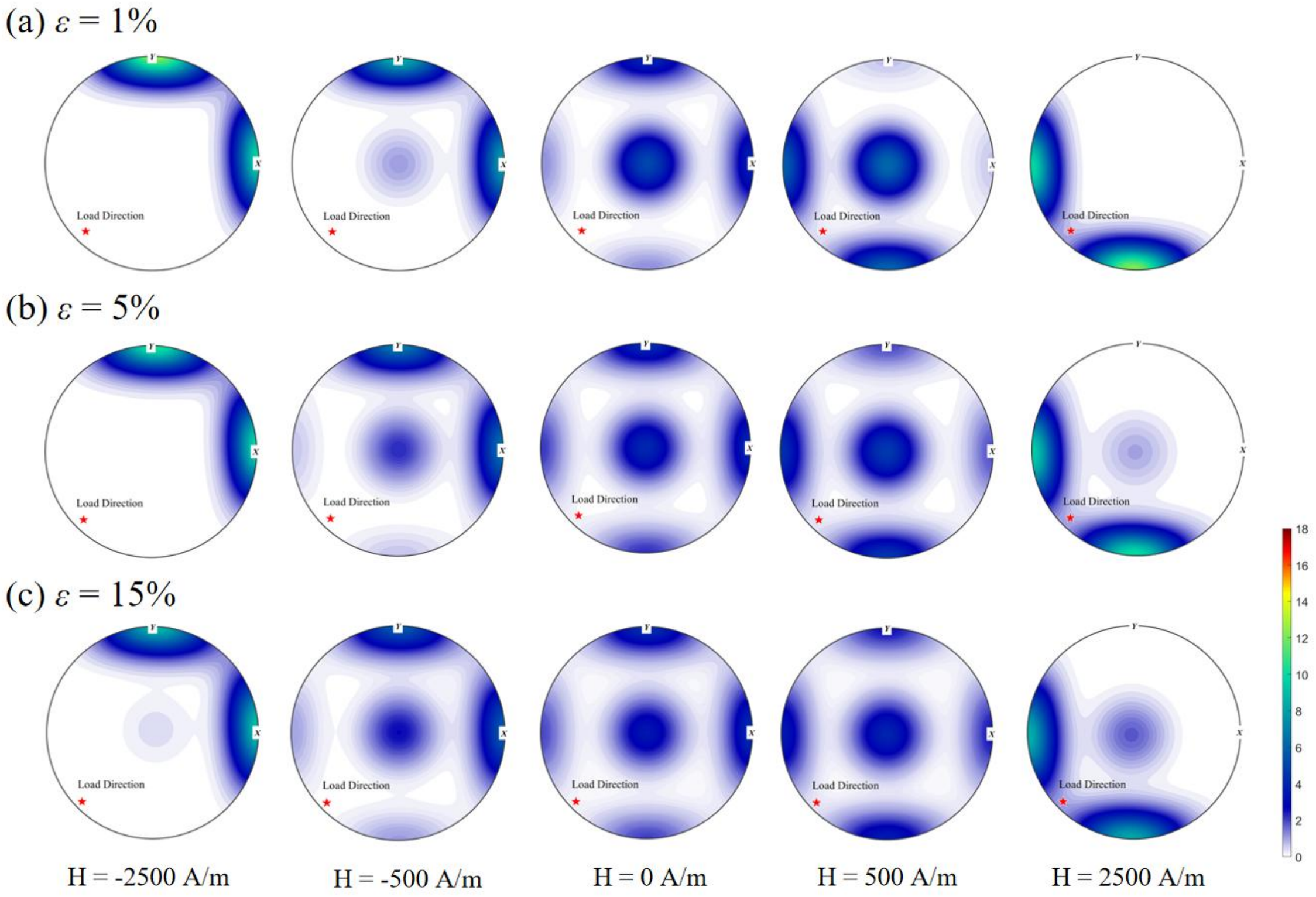

**Fig. 11.** Magnetic-texture evolution at different strains and applied magnetic fields: (a) $\varepsilon = 1\%$, (b) $\varepsilon = 5\%$, and (c) $\varepsilon = 15\%$.

## *4.2 Micro-mechanisms of the magnetoelastic effect*

Although magnetic texture visualizes the full domain orientation distribution, its complex spatial pattern makes quantitative comparison between stress states difficult. Therefore, a scalar measure of a representative domain family is required. For NO Fe–3%Si, magnetic-domain orientations preferentially concentrate around the $<100>$ easy magnetization axes owing to cubic magnetocrystalline anisotropy, and magnetization mainly proceeds through the selective expansion and contraction of the $<100>$ domain family. Thus, its total volume fraction provides a characteristic measure of stress-dependent magnetic-texture reconstruction.

Because the domain orientations are discretely distributed and are not necessarily located exactly along the ideal easy axes, a Gaussian weighting function is used to evaluate the effective volume fraction of the $<100>$ domain family:

$$f_{<100>} = \sum_{\beta=1}^{N} f_{\beta} G_{\eta}\left(\boldsymbol{\alpha}_{\beta}\right). \tag{21}$$

Here, $f_{\beta}$ and $\boldsymbol{\alpha}_{\beta}$ denote the volume fraction and orientation of the $\beta$-th magnetic domain, respectively, while $G_{\eta}$ is a normalized Gaussian kernel centered on the $<100>$ directions. A kernel width of $\eta=0.1$ is adopted. Thus, domains close to an ideal $<100>$ direction make a larger contribution, whereas those farther away receive a smaller weight. Details of the kernel definition, normalization, and discretization are provided in **Appendix D**.

Using $f_{<100>}$, the non-monotonic magnetoelastic response in Fig. 7 and previous studies (Hubert, 2019; Perevertov, 2017; Perevertov et al., 2015) can be interpreted from the perspective of magnetic-domain evolution. Fig. 12 (a–c) presents the evolution of $f_{<100>}$ during magnetization under different applied stresses. Three stress regimes can be identified. In regime I, below approximately 50 MPa, the curves retain a broad single-peak profile and change only gradually, corresponding to the conventional macroscopic magnetoelastic response. In regime II, between approximately 50 and 120 MPa, the curves are strongly reconstructed and develop multiple extrema. This stress-sensitive <100> domain-family evolution coincides with the anomalous, non-monotonic variation of the macroscopic hysteresis parameters. Above 120 MPa, the curves in regime III become nearly coincident, indicating saturation of the stress-induced reconstruction of magnetic texture.

The origin of these three regimes can be understood from the stress dependence of the average magnetoelastic energy density of the <100> domain family, as shown in Fig. 12(d). At low stresses, the first-order magnetoelastic energy density dominates, leading to a gradual modification of the domain evolution path. At intermediate stresses, the second-order contribution becomes dominant and reverses the stress dependence of the magnetoelastic energy density. This large energy variation redistributes the <100> domain-family volume fractions and produces the anomalous macroscopic magnetoelastic response. At high stresses, the magnetoelastic energy density is constrained by the prescribed limit and progressively approaches saturation. Further stress increments therefore exert little influence on the domain evolution, explaining the saturation of the macroscopic magnetic response. These results demonstrate that applied stress alters the macroscopic hysteresis behavior by modifying the magnetoelastic energy density and, consequently, the evolution path of the <100> domain family. The observed non-monotonic magnetoelastic effect arises from the successive dominance of the first-order energy, second-order energy, and energy-limit constraint over different stress regimes.

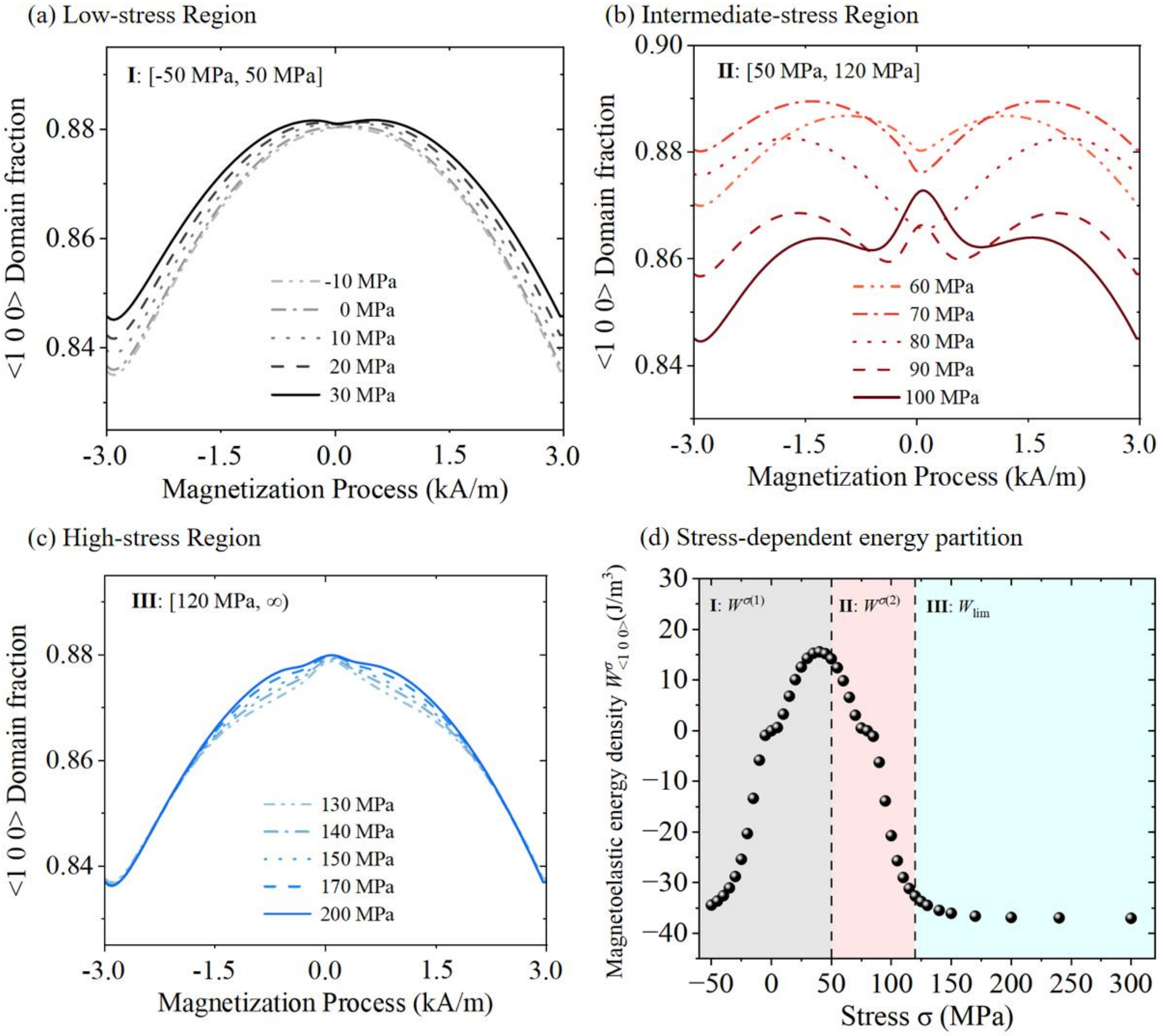

**Fig. 12.** Stress-dependent magnetoelastic mechanism governing magnetic-domain evolution. (a–c) Evolution of the <100> domain-family volume fraction in the low-, intermediate-, and high-stress regimes, respectively. (d) Stress dependence of the magnetoelastic energy density ($W^{\sigma}_{<100>}$), showing regimes dominated by the first-order term, second-order term, and energy-limit constraint.

### *4.3 Micro-mechanisms of the magnetoplastic effect*

Similarly, the plastic-strain-induced degradation of the hysteresis response in Fig. 8 and that observed in experiments (Hergli et al., 2018; Iordache et al., 2003) can be interpreted from the magnetic-domain evolution. The evolution of the <100> domain-family volume fraction during plastic deformation is shown in Fig. 13. With increasing plastic strain, its mean value decreases from approximately 0.87 to 0.44, and the periodic variation induced by the alternating magnetic field progressively weakens. As shown in the insets, clear cyclic fluctuations remain at a strain of approximately 0.01 but are strongly reduced at strains of 0.05, 0.10, and 0.15. Thus, unlike the stress-dependent non-monotonic evolution in the elastic regime, magnetic-domain evolution during plastic deformation shows monotonic degradation: both the concentration around the <100> easy axes and the field-driven variation decrease with increasing plastic strain.

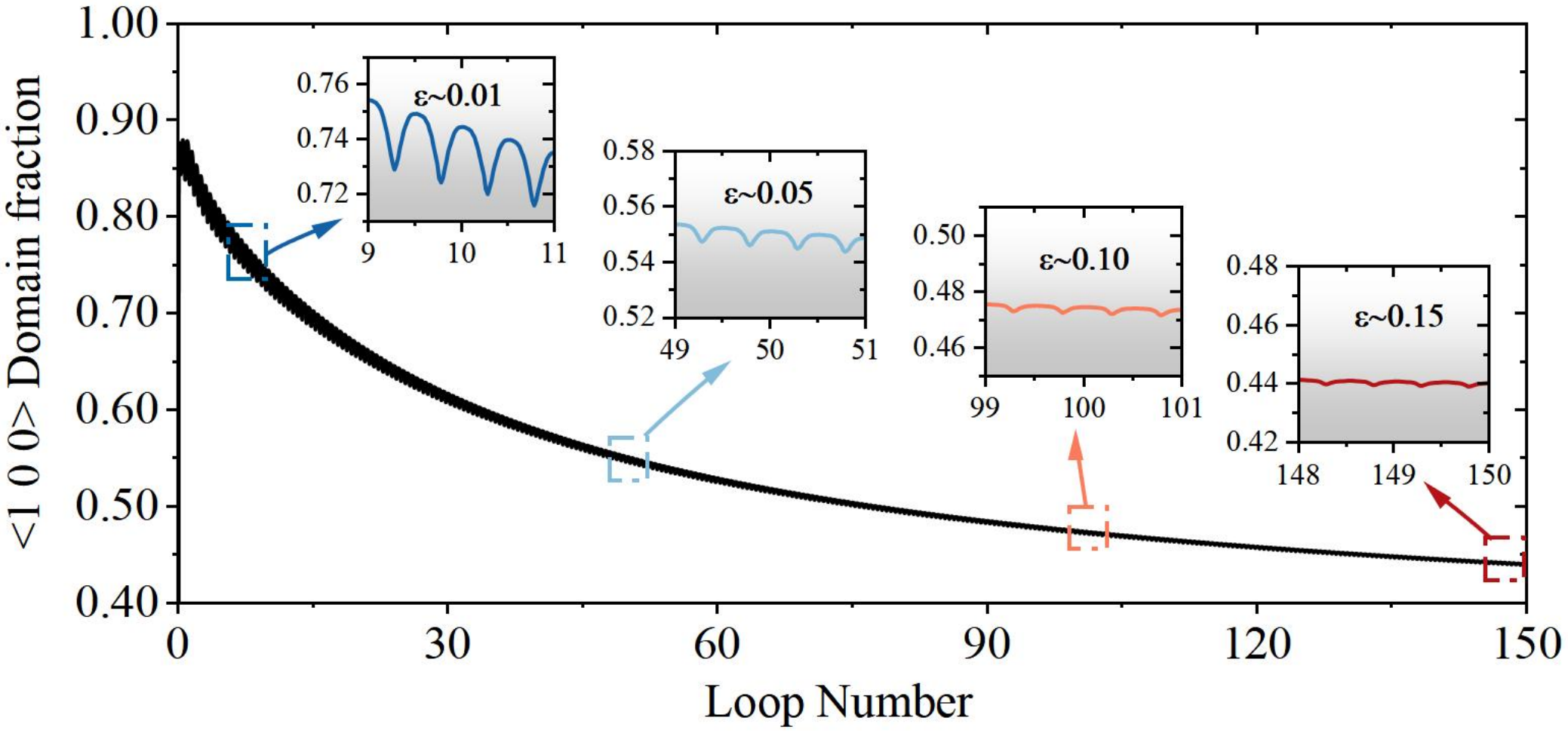

**Fig. 13.** Evolution of the <100> domain-family volume fraction during plastic deformation. The insets show the magnified variation amplitudes within cycles at different strain levels.

To quantitatively connect the microscopic domain evolution with the macroscopic hysteresis response, three shape parameters are extracted from the ascending branch of the <100> domain-family volume fraction curve, as illustrated in Fig. 14(a2). The evolution amplitude $\delta_f$ measures the maximum variation in the <100> domain fraction during magnetization and therefore characterizes the attainable magnitude of domain-wall displacement. The evolution slope $m=\mathrm{d}f_{<100>}/\mathrm{d}H$ characterizes the rate of domain redistribution with respect to the applied magnetic field. The evolution lag $\delta_H$, defined by the horizontal shift of the domain-fraction peak relative to $H=0$, measures the delay in domain response during field reversal. Their macroscopic counterparts, defined from the hysteresis loop in Fig. 14(a1), are the magnetization variation amplitude $\Delta_M$, the differential susceptibility $\chi=\mathrm{d}M/\mathrm{d}H$, and the hysteresis width $\Delta_H$, respectively.

The strain-dependent correlations between these microscopic and macroscopic shape parameters are presented in Fig. 14 (b1–b3). First, both $\delta_f$ and $\Delta_M$ decrease monotonically with increasing plastic strain and exhibit closely correlated evolution. The decrease in $\delta_f$ indicates that the range of field-driven domain-wall displacement is progressively restricted. Consequently, the attainable redistribution of domain volume fractions is reduced, leading directly to the decrease in the macroscopic magnetization variation $\Delta_M$.

Second, the average magnitudes of $m$ and $\chi$ decrease simultaneously with plastic strain. Because $m$ describes the variation in domain volume fraction produced by a unit increment in magnetic field, its reduction indicates a slower domain-wall response to magnetic loading. This microscopic retardation manifests macroscopically as a decrease in differential susceptibility, meaning that the plastically deformed material becomes increasingly difficult to magnetize.

Finally, both the microscopic evolution lag $\delta_H$ and the macroscopic hysteresis width $\Delta_H$ increase with plastic strain. As the density of deformation-induced dislocations increases, a larger magnetic driving force is required for domain walls to overcome the pinning barriers and complete the redistribution between oppositely oriented domains. The resulting delay in magnetic-domain evolution increases $\delta_H$, which directly corresponds to the broadening of the hysteresis loop and the increase in coercive field.

These correlated evolutions demonstrate that dislocation pinning governs the magnetoplastic response. Increasing dislocation density restricts the displacement range of domain walls, reduces their response rate, and increases their evolution lag. These three microscopic effects are manifested macroscopically as a reduced magnetization variation, decreased differential susceptibility, and increased coercive field, respectively. The progressive degradation of the hysteresis loops during plastic deformation can therefore be attributed to the restriction of magnetic-domain evolution by deformation-induced dislocations.

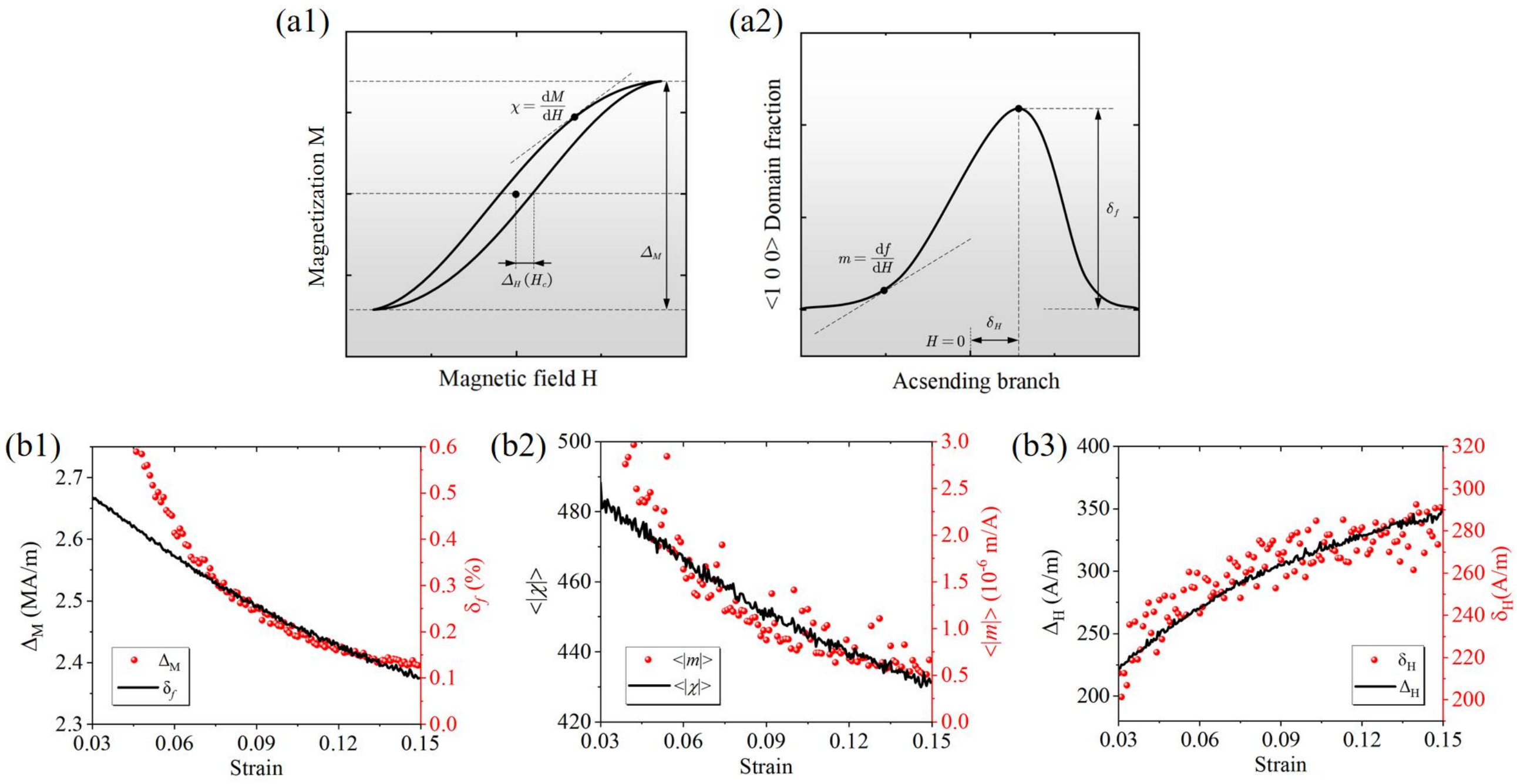

**Fig. 14.** Definitions and strain-dependent evolution of magnetic shape parameters. (a1) Macroscopic parameters: maximum magnetization amplitude $\Delta_M$, differential susceptibility $\chi$, and coercive field $\Delta_H$. (a2) Microscopic parameters: maximum expansion magnitude $\delta_f$, evolution slope m, and dynamic lag $\delta_H$. (b1–b3) Correlations between $\Delta_M$ and $\delta_f$, $\chi$ and $m$, and $\Delta_H$ and $\delta_H$, respectively.

# 5. Conclusion

In this study, a magneto-elastoplastic constitutive framework is developed to describe the magnetic responses of ferromagnetic materials during elastoplastic deformation. The principal conclusions are as follows.

First, the framework integrates dislocation and magnetic-domain evolution within crystal plasticity. Their interactions are described through two mechanisms: stress modifies the magnetoelastic energy governing domain redistribution, while deformation-induced dislocations impede domain-wall motion through the pinning effect.

Second, the model captures the magneto-elastoplastic responses of NO Fe–3%Si, including the non-monotonic stress dependence, tension–compression asymmetry, and saturation behavior in the elastic regime, as well as the progressive broadening and compression of hysteresis loops during plastic deformation.

Finally, the model captures the evolution of magnetic texture and the characteristic $<100>$ domain family, enabling the magneto-elastoplastic mechanisms to be interpreted at the domain scale. Magnetic loading reconstructs the magnetic texture by redistributing volume fractions among $<100>$ domain variants through their selective expansion and contraction. In the elastic regime, stress modifies the magnetoelastic energy and thereby changes the domain-evolution path; the dominance of different energy contributions over different stress ranges gives rise to the non-monotonic magnetoelastic response. In the plastic regime, dislocation pinning impedes domain-wall displacement, reducing its amplitude and rate while increasing its lag, which leads to the macroscopic magnetoplastic degradation.

The proposed framework thus establishes a physics-based connection between evolving microstructures and macroscopic magnetic hysteresis under elastoplastic deformation.

## Declaration of competing interest

The authors declare that they have no known competing financial interests or personal relationships that could have appeared to influence the work reported in this paper.

## Acknowledgment

H. D. and Y. Z. acknowledges the financial support provided by the National Natural Science Foundation of China (Grant No. 12588301) and the Science Challenge Project (No. TZ2025016). J. S. acknowledges the financial support provided by the German Research Foundation (DFG) through CRC/TRR 270, project A07 (Project No. 405553726).

# Appendix A. Derivation of Equilibrium Domain Volume Fractions

This section derives the equilibrium domain volume fractions in Eq. (11). Consider a single crystal with total volume $V$, divided into $\mathcal{N}$ equivalent elementary volume units of volume $V_0$:

$$V = \mathcal{N} V_0 . \tag{A.1}$$

For $N$ discrete magnetic-domain states, the $\beta$-th domain occupies $\mathcal{N}_\beta$ elementary units. Its volume fraction is

$$f_\beta = \frac{\mathcal{N}_\beta}{\mathcal{N}}, \ \sum_{\beta=1}^{N} f_\beta = 1 . \tag{A.2}$$

Here, $f_\beta$ is the volume fraction of the $\beta$-th domain, and $W_\beta$ is its potential energy density. The total energy of a domain configuration is

$$E\left(\left\{f_\beta\right\}\right) = \mathcal{N} V_0 \sum_{\beta=1}^{N} f_\beta W_\beta . \tag{A.3}$$

The probability of observing this configuration follows a Boltzmann-type distribution:

$$P\left(\left\{f_\beta\right\}\right) \propto \Omega\left(\left\{f_\beta\right\}\right) \exp\left[-\frac{E\left(\left\{f_\beta\right\}\right)}{E_f}\right] . \tag{A.4}$$

Here, $E_f$ is the generalized fluctuation energy, and $\Omega(\{f_\beta\})$ is the number of microscopic arrangements corresponding to the same domain fractions. It is given by

$$\Omega\left(\left\{f_\beta\right\}\right) = \frac{\mathcal{N}!}{\mathcal{N}_1! \mathcal{N}_2! \cdots \mathcal{N}_N!} . \tag{A.5}$$

Using Stirling’s approximation gives

$$\ln \Omega\left(\left\{f_\beta\right\}\right) \approx -\mathcal{N} \sum_{\beta=1}^{N} f_\beta \ln f_\beta . \tag{A.6}$$

Substitution into Eq. (A.4) yields

$$P\left(\left\{f_\beta\right\}\right) \propto \exp\left[-\mathcal{N} \sum_{\beta=1}^{N} \left(f_\beta \ln f_\beta + A_s f_\beta W_\beta\right)\right], \tag{A.7}$$

where $A_s = V_0/E_f$ is the inertia factor. A larger $A_s$ increases the sensitivity of the domain distribution to the energy difference among domain states.

The most probable distribution is obtained by maximizing Eq. (A.7) subject to the normalization condition in Eq. (A.2). Introducing the Lagrange multiplier $\lambda$ gives

$$L = \sum_{\beta=1}^{N} \left(f_\beta \ln f_\beta + A_s f_\beta W_\beta\right) + \lambda \left(\sum_{\beta=1}^{N} f_\beta - 1\right). \tag{A.8}$$

The stationary condition with respect to $f_\beta$ is

$$\frac{\partial L}{\partial f_\beta} = \ln f_\beta + 1 + A_s W_\beta + \lambda = 0, \ \forall \beta = 1, 2, \ldots, N . \tag{A.9}$$

Thus, $f_\beta = \exp(-A_s W_\beta)\exp(-1-\lambda)$. Applying the normalization condition gives

$$f_\beta = \frac{\exp\left(-A_s W_\beta\right)}{\sum_{i=1}^{N} \exp\left(-A_s W_i\right)} . \tag{A.10}$$

Therefore, domains with lower potential energy density $W_\beta$ occupy larger equilibrium volume fractions.

## Appendix B. Expressions for Magnetoelastic Energy Density Considering First- and Second-Order Stress Effects

This section provides the expressions for magnetoelastic energy density. Ferromagnetic materials exhibit magnetostriction under the influence of an applied magnetic field. This strain is typically characterized by the magnetostrictive coefficients $\lambda_{100}$ and $\lambda_{111}$. The expression for magnetostriction in the Crystal Frame (CF) is given as follows:

$$\boldsymbol{\varepsilon}_{\beta}^{\mu} = \frac{3}{2} \begin{bmatrix} \lambda_{100}\left(\alpha_{\beta 1}^{2} - \frac{1}{3}\right) & \lambda_{111}\alpha_{\beta 1}\alpha_{\beta 2} & \lambda_{111}\alpha_{\beta 1}\alpha_{\beta 3} \\ \lambda_{111}\alpha_{\beta 1}\alpha_{\beta 2} & \lambda_{100}\left(\alpha_{\beta 2}^{2} - \frac{1}{3}\right) & \lambda_{111}\alpha_{\beta 2}\alpha_{\beta 3} \\ \lambda_{111}\alpha_{\beta 1}\alpha_{\beta 3} & \lambda_{111}\alpha_{\beta 2}\alpha_{\beta 3} & \lambda_{100}\left(\alpha_{\beta 3}^{2} - \frac{1}{3}\right) \end{bmatrix}_{CF} . \tag{B.1}$$

Furthermore, the magnetoelastic energy density induced by magnetostriction can be expressed by $W_{\beta}^{\sigma} = -\boldsymbol{\varepsilon}_{\beta}^{\mu} : \boldsymbol{\sigma}$. Previous studies noted that certain materials exhibit non-monotonic magnetization characteristics in response to stress (Perevertov, 2017). It indicates that considering morphic effects is capable of describing the phenomenon (Kraus, 1988; Mason, 1951; Mueller, 1940), yielding the following expression (Hubert, 2019):

$$W_{\beta}^{\sigma} = -\boldsymbol{\varepsilon}_{\beta}^{\mu} : \boldsymbol{\sigma}_{\beta} - \frac{1}{2} M_{s}^{2} \left(\boldsymbol{\alpha}_{\beta} \otimes \boldsymbol{\alpha}_{\beta}\right) : \left(\boldsymbol{\sigma} : \mathbf{E}_{\beta} : \boldsymbol{\sigma}\right) = W_{\beta}^{\sigma(1)} + W_{\beta}^{\sigma(2)} , \tag{B.2}$$

where $\mathbf{E}_{\beta}$ represents the sixth-order magnetostriction tensor. It is evident that the first-order stress magnetoelastic energy density corresponds to the classical expression. For the isotropic case, the second-order magnetoelastic energy density can be expressed in a compact tensor form as follows:

$$W_{\beta}^{\sigma(2)} = -\frac{3}{2} \lambda' \mathbf{Q}_{\beta} : \mathbf{A} - \frac{3}{2} \lambda'' \mathbf{Q}_{\beta} : \mathbf{B} , \tag{B.3}$$

where $\mathbf{Q}_\beta = \boldsymbol{\alpha}_\beta \otimes \boldsymbol{\alpha}_\beta - \frac{1}{3}\mathbf{I}$, with $\mathbf{I}$ denoting the second-order identity tensor. The stress-dependent tensors $\mathbf{A}$ and $\mathbf{B}$ are defined in the crystal frame as follows:

$$\mathbf{A} = \begin{bmatrix} \sigma_{11}^2 - \sigma_{22}\sigma_{33} & \sigma_{12}\mathrm{tr}(\boldsymbol{\sigma}) & \sigma_{13}\mathrm{tr}(\boldsymbol{\sigma}) \\ \sigma_{12}\mathrm{tr}(\boldsymbol{\sigma}) & \sigma_{22}^2 - \sigma_{11}\sigma_{33} & \sigma_{23}\mathrm{tr}(\boldsymbol{\sigma}) \\ \sigma_{13}\mathrm{tr}(\boldsymbol{\sigma}) & \sigma_{23}\mathrm{tr}(\boldsymbol{\sigma}) & \sigma_{33}^2 - \sigma_{11}\sigma_{22} \end{bmatrix}_{CF}, \tag{B.4}$$

$$\mathbf{B} = \begin{bmatrix} \sigma_{23}^2 - \sigma_{22}\sigma_{33} & \sigma_{33}\sigma_{12} - \sigma_{13}\sigma_{23} & \sigma_{22}\sigma_{13} - \sigma_{12}\sigma_{23} \\ \sigma_{33}\sigma_{12} - \sigma_{13}\sigma_{23} & \sigma_{13}^2 - \sigma_{11}\sigma_{33} & \sigma_{11}\sigma_{23} - \sigma_{12}\sigma_{13} \\ \sigma_{22}\sigma_{13} - \sigma_{12}\sigma_{23} & \sigma_{11}\sigma_{23} - \sigma_{12}\sigma_{13} & \sigma_{12}^2 - \sigma_{11}\sigma_{22} \end{bmatrix}_{CF}. \tag{B.5}$$

Here, $\mathrm{tr}(\boldsymbol{\sigma}) = \sigma_{11} + \sigma_{22} + \sigma_{33}$ denotes the trace of the stress tensor, and all components are expressed in the crystal frame.

# Appendix C. Statistical Motivation and Assumptions of the Pinning Coefficient and Inertia Factor Based on the Statistical Pinning Barrier Theory

The statistical pinning barrier model is adopted to establish the relationship between magnetic properties and microstructural defects (Kronmüller & Fähnle, 2003). As illustrated in Fig. C1, assuming a 1D rigid domain wall with an area $F_B$ and domain width $L_3$ undergoing translation $z$ through a medium containing randomly distributed defects. The interaction between the domain wall and a single defect at position $z_j$ is determined by the derivative of the interaction potential $\phi$, given by $p_j(z-z_j)=-\frac{\mathrm{d}}{\mathrm{d}z}\phi(z-z_j)$. The total pinning force $P(z)$ and the restoring force gradient $R(z) = \mathrm{d}P/\mathrm{d}z$ exerted on the domain wall by all defects are obtained by $P(z)=\sum_j p_j(z-z_j)$. Assuming a large number of statistically independent defects wtih density $N$, the total pinning force $P(z)$ is approximated as a zero-mean, stationary, and differentiable Gaussian random process. Consequently, its gradient $R(z)$ also follows a Gaussian distribution:

$$f(P)=\frac{1}{\sqrt{2\pi B_0}}\exp\left(-\frac{P^2}{2B_0}\right) \text{ and } f(R)=\frac{1}{\sqrt{2\pi B_1}}\exp\left(-\frac{R^2}{2B_1}\right). \tag{C.1}$$

The variances $B_0$ and $B_1$ of these distributions are proportional to the defect density $N$, such that $B_0=\mathrm{var}(P)=n\,\mathrm{var}(p_j)=NF_BL_3\mathrm{var}(p_j)\propto N$ and $B_1\propto N$. Following Kronmüller and Fähnle (2003), the random pinning-force field is characterized by three quantities:

(1) The average wavelength $2L_0=2\pi(B_0/B_1)^{1/2}$, defined as the average distance between successive zero crossings of $P(z)$ in the same direction.

(2) The average magnitude of reciprocal slope $\overline{(1/|R|)}_{P=0}=(\pi/2B_1)^{1/2}$, evaluated at occupied stable equilibrium positions satisfying $P(z_s)=0$ and $R(z_s)<0$.

(3) The average value $\overline{P_{\max}}=(B_0/2\pi)^{1/2}$ of the local maxima of $P_z$. The maximum resistance encountered along a domain-wall displacement path of length $L_3$ is estimated as $P_{\text{extr}} \approx 2\pi^{1/2}\overline{P_{\max}}\left(\ln\frac{L_3}{2L_0}\right)^{1/2}$. The corresponding derivations and approximations are given by Pfeffer (1967).

In the absence of an external magnetic field, the domain wall is assumed to reside at a stable equilibrium position $z_s$, where the random pinning force satisfies $P(z_s)=0$ and $R(z_s)<0$. We first consider the regime of weak external magnetic fields $H$, where the domain wall undergoes a reversible displacement $\Delta z$. In this state, the magnetic driving force $F_{\text{mag}}=2\mu_0 M_s H \cos\varphi_0 F_B$ is balanced by the restoring force $F_{\text{rest}}=R\cdot\Delta z$. The macroscopic magnetization increment $\Delta M$ is geometrically linked to this displacement, allowing the initial susceptibility $\chi^0$ to be expressed as:

$$\chi^0 = \overline{\left(\frac{\Delta M}{H}\right)}_{P=0} = \frac{\mu_0 \left(2M_s \cos\varphi_0\right)^2 F_B}{L_3} \overline{\left(\frac{1}{|R|}\right)}_{P=0} \propto \left(B_1\right)^{-1/2} \propto N^{-1/2}. \tag{C.2}$$

Given that $\overline{(1/R)} \propto (B_1)^{-1/2}$ and $B_1 \propto N$, the proposed scaling is $\chi^0 \propto N^{-1/2}$.

Conversely, as the external magnetic field increases, irreversible displacement (Barkhausen jumps) occurs when the driving force overcomes the resistance peak $P_{\text{extr}}$ within the domain wall’s travel path (Cizeau et al., 1997; Durin & Zapperi, 2004). Equating the magnetic force at coercive field to this maximum resistance peak yields:

$$\mu_0 H_c = \frac{\pi^{1/2}}{M_s F_B \left|\cos\varphi_0\right|} \overline{P_{\max}} \left(\ln\frac{L_3}{2L_0}\right)^{1/2} \propto \left(B_0\right)^{1/2} \propto N^{1/2}. \tag{C.3}$$

Since $\overline{P_{\max}} \propto (B_0)^{1/2}$ and $B_0 \propto N$, the proposed scaling is $H_c \propto N^{1/2}$.

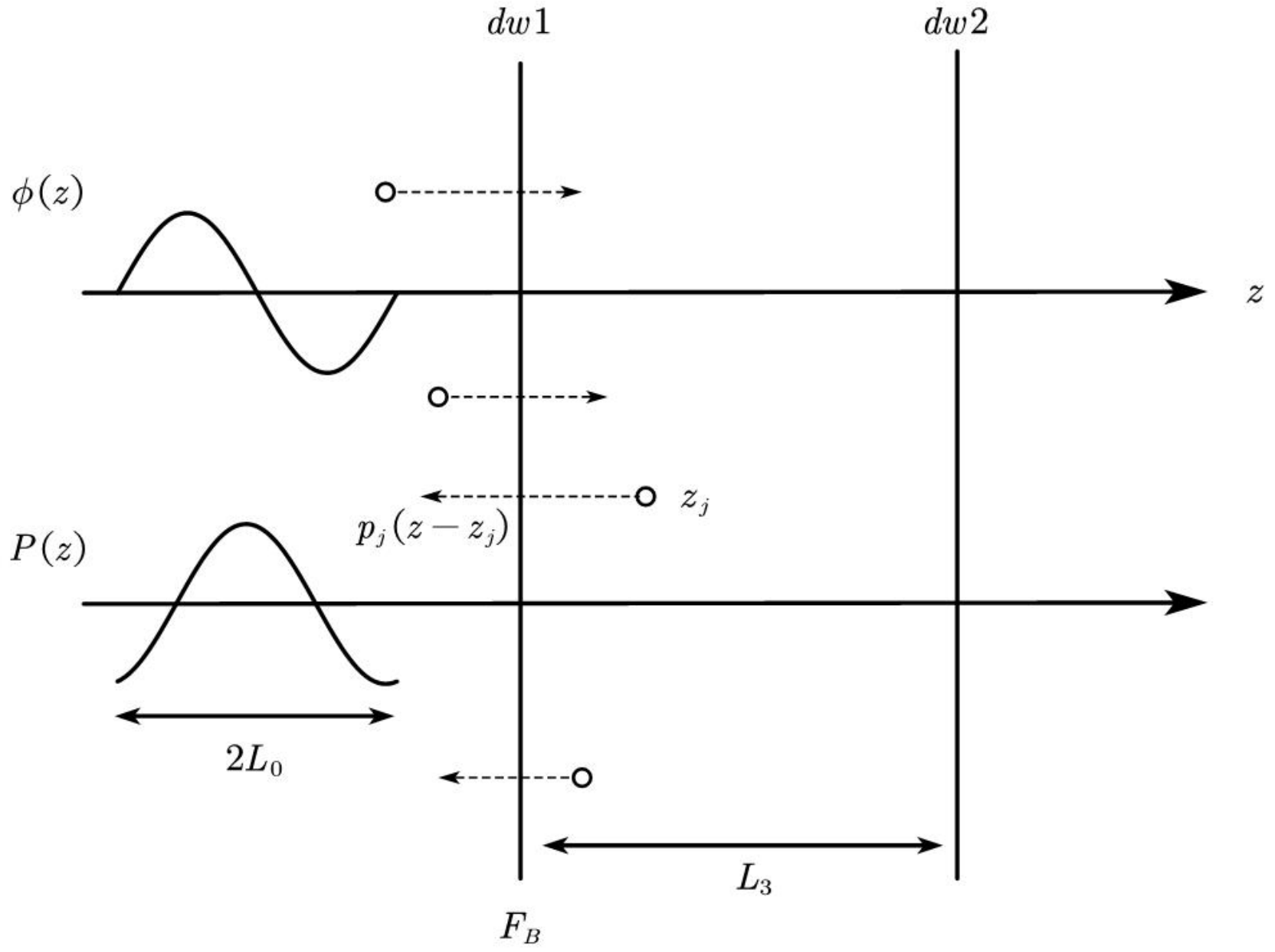

**Fig. C1.** Schematic of random pinning of defects at a rigid domain wall

Considering a realistic crystal system containing both initial defects (denoted by subscript “0”) and deformation-induced dislocations (denoted by subscript “$\rho$”), we phenomenologically assume that their contributions to the characteristic pinning strength and effective restoring stiffness are approximately additive, i.e. $\overline{P_{\text{max}}} \approx \overline{P_{\text{max},0}} + \overline{P_{\text{max},\rho}}$ and $R_{\text{eff}} \approx R_{\text{eff},0} + R_{\text{eff},\rho}$, where $R_{\text{eff}} = \left[\overline{(1/|R|)}_{P=0}\right]^{-1}$. Converting the defect density $N$ to the deformation-induced dislocation density $\rho - \rho_0$, the mean statistical metrics become:

$$\overline{P_{\text{max}}}(\rho) = \overline{P_{\text{max},0}} + C_P N^{1/2} = \overline{P_{\text{max},0}} + \frac{C_P}{l^{1/2}}(\rho - \rho_0)^{1/2}, \tag{C.4}$$

$$R_{\text{eff}}(\rho) = R_{\text{eff},0} + C_R N^{1/2} = R_{\text{eff},0} + \frac{C_R}{l^{1/2}}(\rho - \rho_0)^{1/2}. \tag{C.5}$$

Applying $H_c \propto \overline{P_{\text{max}}}$ and $\chi^0 \propto 1/R_{\text{eff}}$, the macroscopic magnetic properties evolve with the dislocation density as $H_c = H_{c0} + C_H(\rho - \rho_0)^{1/2}$ and $\chi^0 = \chi_0^0/[1 + C_\chi(\rho - \rho_0)^{1/2}]$. Here, $C$ denotes a coefficient governing the contribution of pinning-site density, with the subscript identifying the corresponding physical quantity. And $l$ is the characteristic dislocation length, taken as the mean free path between pinning sites. In this study, the pinning coefficient $k$ represents the hysteresis loss, and the inertia factor $A_s$ defines the shape of the anhysteretic curve. Therefore, the physical evolution of these constitutive parameters under plastic deformation is formulated as:

$$k = k_0 \left[ 1 + C_k \left( \rho - \rho_0 \right)^{1/2} \right] \text{and } A_s = \frac{A_{s0}}{1 + C_{As} \left( \rho - \rho_0 \right)^{1/2}} . \tag{C.6}$$

Accordingly, $C_k$ and $C_{As}$ are termed the irreversible and reversible domain-wall resistance coefficients, respectively. The irreversible domain-wall resistance coefficient $C_k$ quantifies the resistance associated with pinning-depinning events during irreversible domain-wall motion, which gives rise to dissipative loss. In contrast, the reversible domain-wall resistance coefficient $C_{As}$ quantifies the constraint on the reversible bowing of domain walls between pinning sites.

# Appendix D. Computational robustness and definition of the <100> domain-family volume fraction

To examine the robustness of the numerical results, this appendix summarizes the effects of mesh density, number of magnetic domains, crystallographic texture, initial magnetic texture, and the numerical definition of the <100> domain-family volume fraction.

Convergence analyses were performed using four mesh densities, $10^3$, $12^3$, $15^3$, and $20^3$ elements, and four numbers of magnetic domains, 902, 1602, 2706, and 4098, as shown in Fig. D1. The mechanical response converges with increasing mesh density, while the magnetic hysteresis loop and <100> domain-fraction evolution become nearly unchanged when the domain number reaches 2706. Therefore, $15^3$ elements and 2706 magnetic domains are adopted.

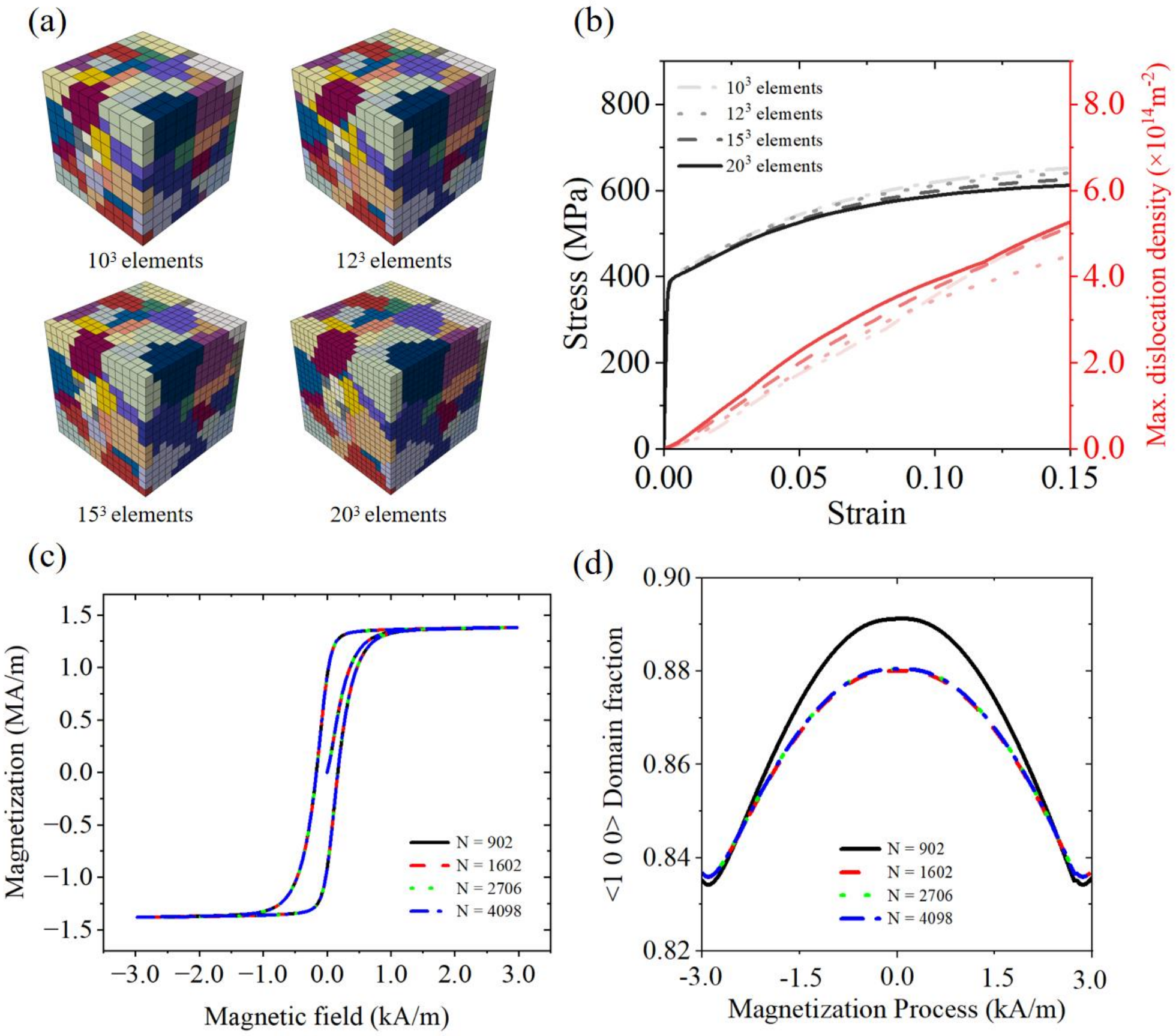

**Fig. D1.** Computational convergence analysis: (a) polycrystal models with various mesh densities; (b) stress-strain curves and maximum dislocation density evolution; (c) hysteresis loops with varying numbers of domains; (d) evolution of domain fractions.

The influence of crystallographic texture is examined using four random polycrystalline textures, as shown in Fig. D2. The mechanical response, dislocation-density evolution, hysteresis loops, and <100> domain-family volume fraction evolution remain nearly unchanged among these cases, indicating that the main conclusions are insensitive to the specific random crystallographic texture. Besides, the effect of the initial magnetic texture is evaluated in Fig. D3 by comparing several random initial domain distributions with an averaged distribution. The resulting hysteresis loops and domain-fraction evolutions are almost identical, showing that the magnetic response is not sensitive to the initial allocation of magnetic domains.

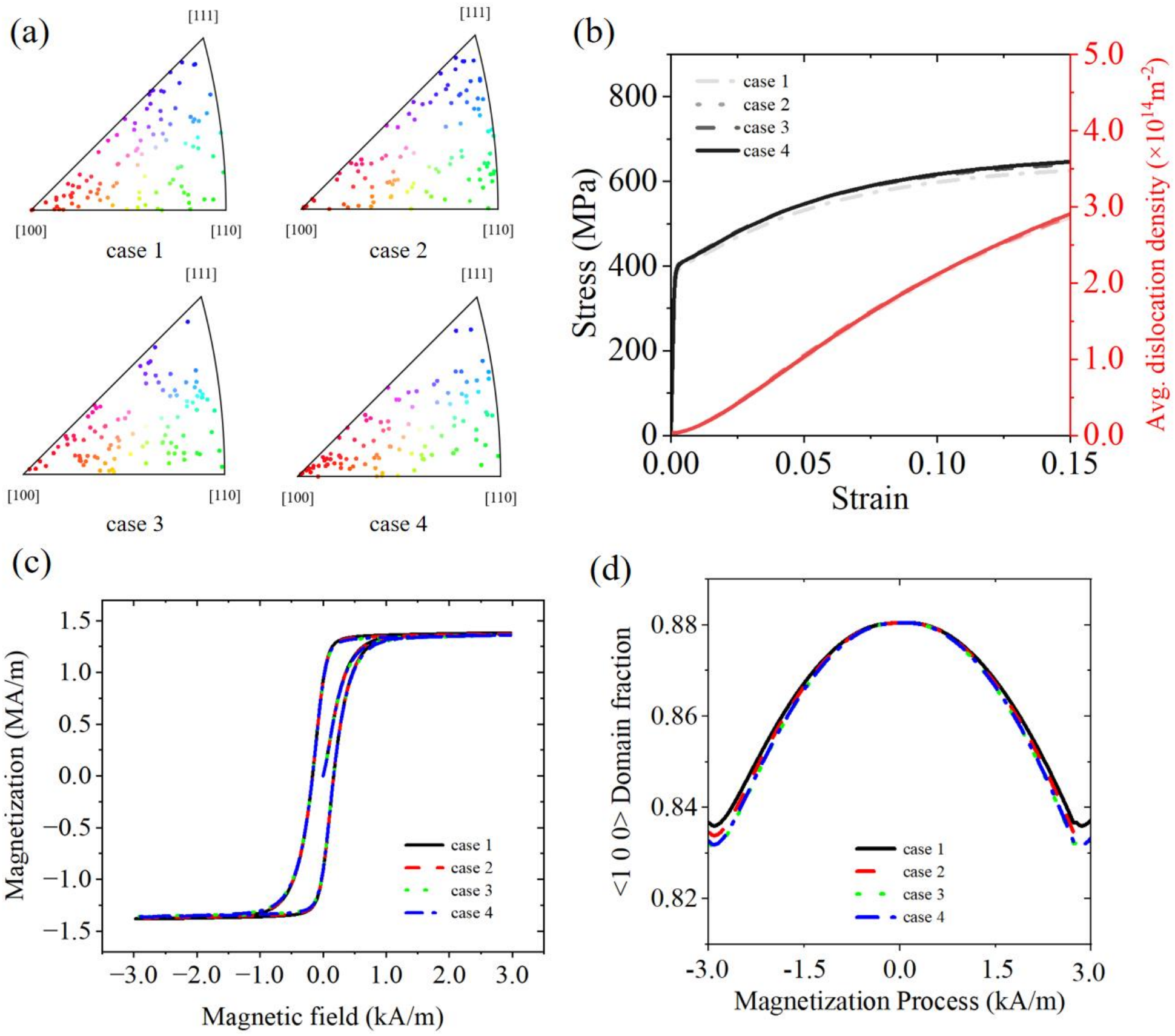

**Fig. D2.** Influence of random textures on the simulation results: (a) inverse pole figures of four random textures; (b) macroscopic stress-strain curves and average dislocation density evolution; (c) magnetic hysteresis loops; (d) evolution of domain fractions.

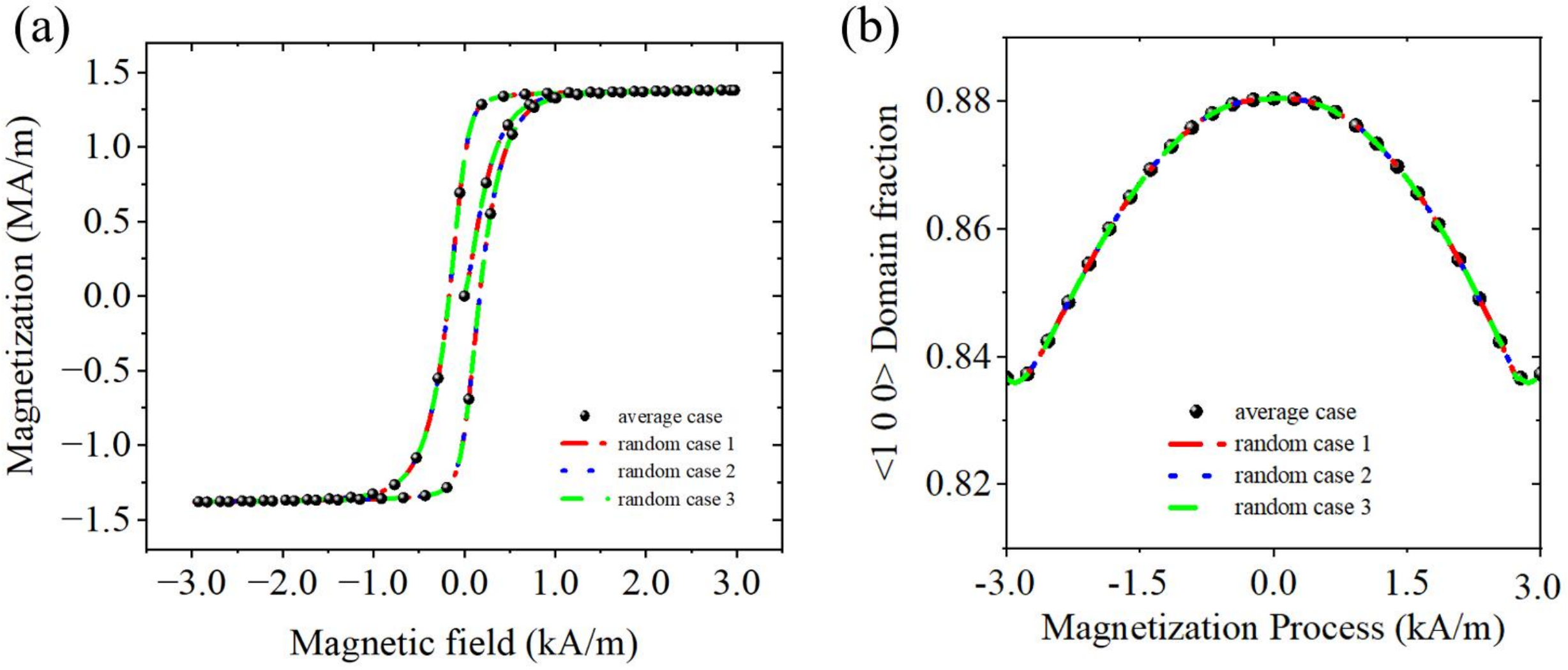

**Fig. D3.** Comparison of different random magnetic textures and the average distribution case: (a) magnetic hysteresis loops; (b) evolution of domain fraction during the magnetization process.

For the discussion in Section 4, the <100> domain-family volume fraction is used to quantify magnetic-texture evolution. Since directly summing the domains exactly located along the <100> directions is sensitive to orientation discretization, a Gaussian-kernel-smoothed definition is adopted:

$$f_{<100>} = \int_{S^2} f(\boldsymbol{\alpha}) G_\eta(\boldsymbol{\alpha}) \mathrm{d}\Omega, \tag{D.1}$$

where $f(\boldsymbol{\alpha})$ is the domain volume-fraction density on the unit sphere and $G_\eta(\boldsymbol{\alpha})$ is a Gaussian weight centered on the <100> easy axes. The weighting function is written as

$$G_\eta(\boldsymbol{\alpha}) = \frac{1}{Z_\eta} \sum_{k=1}^{3} \exp\left[-\frac{1-\alpha_k^2}{2\eta^2}\right], \; Z_\eta = 1 + 2\exp\left(-\frac{1}{2\eta^2}\right), \tag{D.2}$$

where $\alpha_k$ is the $k$-th component of the domain orientation $\boldsymbol{\alpha}$. The normalization factor $Z_\eta$ ensures that $G_\eta=1$ when the domain orientation coincides with a $<100>$ direction, while $0<G_\eta(\boldsymbol{\alpha})\leq 1$. In this work, $\eta=0.1$ is adopted.

For the discrete representation, $f(\boldsymbol{\alpha})\mathrm{d}\Omega=\sum_{\beta=1}^{N} f_\beta\, \delta(\boldsymbol{\alpha}-\boldsymbol{\alpha}_\beta)$, Eq. (D.1) becomes

$$f_{<100>} = \sum_{\beta=1}^{N} f_\beta G_\eta\left(\boldsymbol{\alpha}_\beta\right), \tag{D.3}$$

where $f_\beta$ and $\boldsymbol{\alpha}_\beta$ are the volume fraction and orientation of the $\beta$-th domain. Thus, domains closer to the $<100>$ axes contribute more strongly, giving a smooth and stable measure of the characteristic domain-family fraction.

The robustness of this definition is verified in Fig. D4 using two different orientation discretization methods. The octahedral method generates orientations from the vertices, edges, and triangular faces of an octahedron, giving $2+4N^2$ orientations on the sphere. The Fibonacci method distributes orientations quasi-uniformly as

$$\theta = 2\pi\left(i-1\right)/\varphi; \psi = \arccos\left(1-2\left(i-0.5\right)/N\right), \tag{D.4}$$

with $\varphi=\left(1+\sqrt{5}\right)/2$, which generates $8N$ orientations. Although the two methods produce different orientation sets, the smoothed $f_{<100>}$ exhibits nearly identical evolution trends. Therefore, the calculated $<100>$ domain-family volume fraction is insensitive to the sampling method.

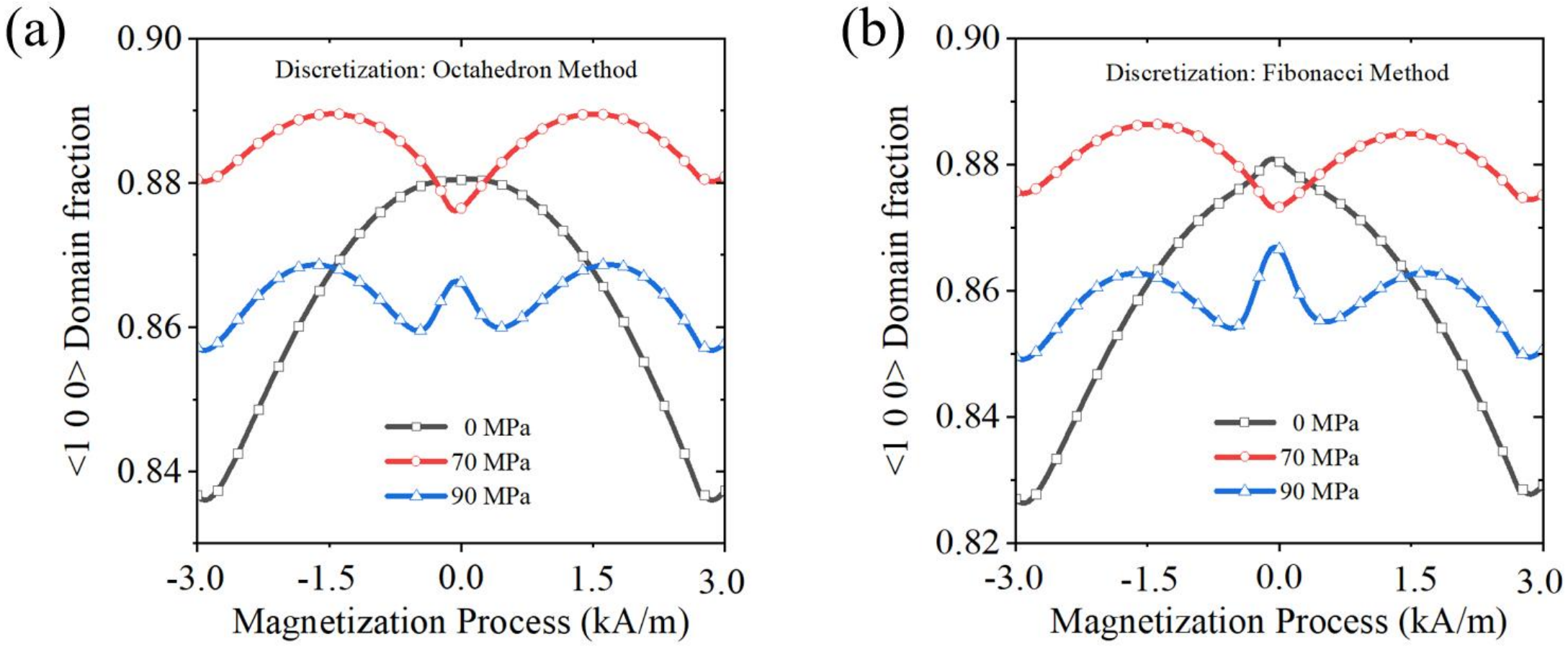

**Fig. D4.** Evolution of the Gaussian-kernel-smoothed <100> domain-family volume fraction during magnetization using (a) octahedral and (b) Fibonacci discretization methods under different stresses.

# Appendix E. Parameter calibration process

The model parameters are calibrated in a sequential manner to reduce the non-uniqueness caused by parameter coupling. The mechanical response is calibrated first, followed by the magnetic response under elastic loading and the magnetoplastic response during plastic deformation.

(1) The mechanical parameters with direct physical meanings are first assigned from the literature. The Burgers vector, activation energy $Q_{\mathrm{SR}}$, obstacle profile exponents $p$ and $q$, reference dislocation velocity $v_0$, dislocation hardening coefficient, and interaction coefficients are taken from reported data for BCC iron or Fe–Si alloys. The remaining parameters controlling yielding, namely the initial dislocation density $\rho_0$ and short-range resistance $\tau_{\mathrm{SR}}$, are calibrated from the temperature-dependent single-crystal yield stresses.

The plastic shear rate on slip system $\alpha$ follows the thermally activated law,

$$\dot{\gamma}^{\alpha} = \rho^{\alpha} b v_0 \exp\left(-\frac{Q_{\mathrm{SR}}}{k_{\mathrm{B}}T}\left(1-\left(\frac{\tau^{\alpha}-\tau_{\mathrm{dis}}^{\alpha}}{\tau_{\mathrm{SR}}}\right)^{p}\right)^{q}\right). \tag{E.1}$$

For a given temperature $T_j$, strain rate $\dot{\varepsilon}$, and Taylor factor $m_i$, the yield stress is estimated as

$$\sigma_y\left(T_j, m_i, \rho_0^{\alpha}, \tau_{\mathrm{SR}}\right) = \frac{1}{m}\left\{\tau_{\mathrm{SR}}\left[1-\left(-\frac{k_{\mathrm{B}}T_j}{Q_{\mathrm{SR}}}\ln\left(\frac{\mathrm{Ns}\,\dot{\varepsilon}}{m_i \rho_0^{\alpha} b v_0}\right)\right)^{1/q}\right]^{1/p} + \mu b\sqrt{K\rho_0}\right\}, \tag{E.2}$$

where Ns is the number of slip systems, $\mu$ is the shear modulus, and $K$ is the averaged dislocation interaction coefficient, calculated by $K=\mathrm{N}_{\mathrm{s}}^{-1}\sum_{\beta=1}^{\mathrm{N}_{\mathrm{s}}}\chi^{\alpha\beta}$. The Taylor factor connects the macroscopic and slip-system quantities through $\dot{\varepsilon}=m_i\dot{\gamma}^{\alpha}$ and $\tau^{\alpha}=m_i\sigma$. The optimal $\rho_0$ and $\tau_{SR}$ are obtained by minimizing

$$\min_{\rho_0^{\alpha},\tau_{\mathrm{SR}}} \Phi\left(\rho_0^{\alpha},\tau_{\mathrm{SR}}\right)=\sum_{i=1}^{N}\sum_{j}\left[\sigma_y\left(T_j,m_i,\rho_0^{\alpha},\tau_{\mathrm{SR}}\right)-\sigma_{y,i}^{\mathrm{exp}}\left(T_j\right)\right]^2, \tag{E.3}$$

subject to

$$\rho_0^{\alpha}\in[10^{10},10^{13}]\,\mathrm{m}^{-2}\ \text{and}\ \tau_{\mathrm{SR}}\in[300,600]\,\mathrm{MPa}. \tag{E.4}$$

This calibration gives $\rho_0^{\alpha}=2.61\times10^{11}\ \mathrm{m}^{-2}$ and $\tau_{\mathrm{SR}}=397.25$ MPa, as shown in Fig. E1.

(2) After the yielding behavior is fixed, the dislocation evolution parameters are calibrated from the strain-hardening response. The multiplication coefficient $k_1$ is determined from the slope of the plastic hardening stage, giving $2.3\times10^{8}\ \mathrm{m}^{-1}$ for the single crystal and $3.65\times10^{8}\ \mathrm{m}^{-1}$ for the polycrystal, where the larger value accounts for the restriction imposed by grain boundaries. The annihilation coefficient $k_2$ is fitted as 30, and the Hall–Petch coefficient $k_{\mathrm{hp}}$ is calibrated from the polycrystalline yield stress as $0.17\ \mathrm{MPa\cdot m}^{1/2}$.

(3) The magnetic parameters are then calibrated. The saturation magnetization, magnetocrystalline anisotropy constants, magnetostriction constants, and morphic coefficients are taken from the literature. The initial pinning coefficient $k_0$, reversible coefficient $c$, and initial inertia factor $A_{s0}$ are determined from the zero-stress hysteresis loop, so that the baseline coercive field, remanence, and loop shape can be reproduced.

(4) The magnetoelastic energy threshold $W_{\mathrm{lim}}$ is calibrated using the hysteresis loop after the stress effect approaches saturation. Here, the saturated stress state is represented by the tensile stress of approximately 120 MPa, giving $W_{\mathrm{lim}}=0.2\ \mathrm{kJ/m}^3$. This threshold prevents the second-order magnetoelastic energy from increasing without bound and allows the model to capture the high-stress saturation of the magnetic response.

(5) Finally, the magnetoplastic coupling parameters $C_k$ and $C_{As}$ are calibrated from the plastic-deformation-dependent hysteresis loops. According to the statistical pinning-barrier relation, $C_k$ controls the increase in the pinning coefficient $k$, while $C_{As}$ controls the decrease in the inertia factor $A_s$. Therefore, $C_k$ is first calibrated from the strain-dependent coercive field, and $C_{As}$ is then calibrated from the strain-dependent remanence with $C_k$ fixed. The obtained values are $C_k=7.05\times10^{-8}\ \mathrm{m}$ and $C_{A_s}=5.65\times10^{-7}\ \mathrm{m}$. The sensitivity analysis in Fig. 9 further confirms that $C_k$ mainly affects the coercive field, whereas $C_{As}$ mainly affects the remanence, indicating that the two coupling parameters have distinguishable physical roles.

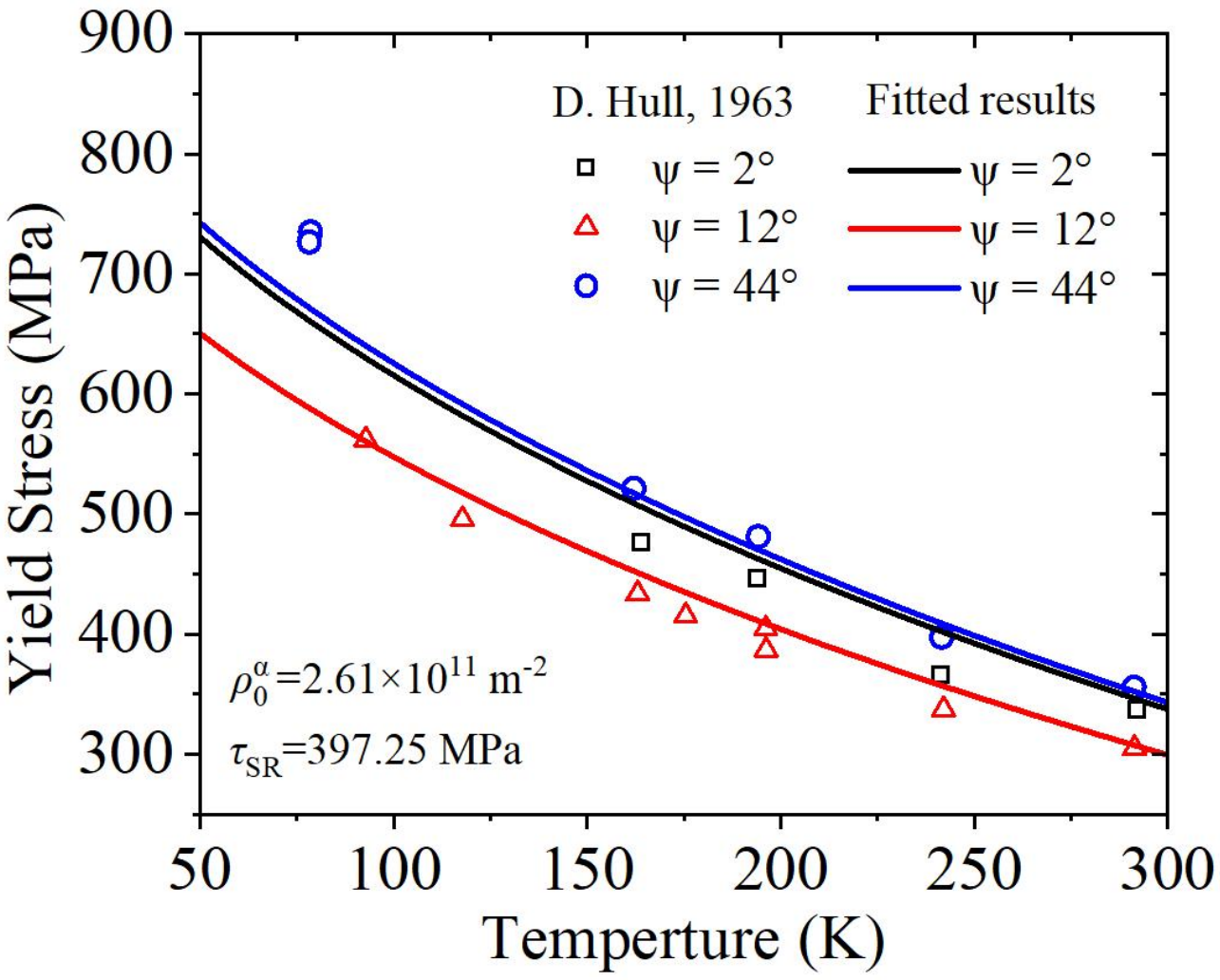

**Fig. E1.** Calibration of $\rho_0^{\alpha}$ and $\tau_{\mathrm{SR}}$ using the temperature-dependent single-crystal yield stresses at different orientations. Symbols represent experimental data (Hull, 1963), and solid lines denote the fitted results.